\documentclass[aps,physrev,reprint,superscriptaddress,longbibliography]{revtex4-2}

\usepackage{amsmath,amssymb,amsthm}
\usepackage{dsfont}
\usepackage{graphicx}
\usepackage{booktabs,array}
\usepackage{url}
\usepackage{placeins}
\usepackage[nolist]{acronym}
\usepackage[table]{xcolor}
\usepackage{pgfplots}
\pgfplotsset{compat=1.18}
\usetikzlibrary{positioning,calc,arrows.meta,decorations.pathreplacing,shapes.geometric}
\usepackage{standalone}
\usepackage{multirow}
\usepackage{iftex}
\usepackage{etoolbox}
\usepackage{fancyhdr}

\edef\originalfigureencoding{\encodingdefault}
\edef\originalfigurefamily{\rmdefault}
\ifPDFTeX
    \usepackage[T1]{fontenc}
    \usepackage{tgtermes}
\else
    \usepackage[no-math]{fontspec}
\fi

\definecolor{citationblue}{HTML}{242D82}
\usepackage[colorlinks,citecolor=citationblue,linkcolor=citationblue,
            urlcolor=citationblue,bookmarks=false]{hyperref}
\usepackage{cleveref}
\AtBeginEnvironment{tikzpicture}{%
    \fontencoding{\originalfigureencoding}%
    \fontfamily{\originalfigurefamily}\selectfont
    \hypersetup{hidelinks}%
}

\fancypagestyle{submission}{%
    \fancyhf{}%
    \fancyhead[L]{\small Cai, R{\"u}benacke, and Gross}%
    \fancyhead[R]{\small Stochastic Decoding of Quantum LDPC Codes}%
    \fancyfoot[C]{\small\thepage}%
}
\fancypagestyle{titlepage}{%
    \fancyhf{}%
    \fancyfoot[C]{\small\thepage}%
}
\definecolor{majority}{HTML}{008747}
\definecolor{history}{HTML}{075BA6}
\definecolor{ink}{HTML}{20252A}
\definecolor{muted}{HTML}{70777D}
\definecolor{rule}{HTML}{D4DADF}
\definecolor{papergray}{HTML}{F5F6F7}

\definecolor{col1}{HTML}{4477AA}
\definecolor{col2}{HTML}{CC6677}
\definecolor{col3}{HTML}{228833}
\definecolor{col5}{HTML}{6A0DAD}
\pgfplotsset{
    every axis/.append style={scale only axis, width=0.8\linewidth, height=0.62\linewidth, ylabel absolute, grid=major, legend cell align=left, legend style={font=\scriptsize}, title style={yshift=-1ex}, xlabel style={text depth=2ex}},
    s1/.style={col1, mark=*},
    s2/.style={col2, mark=square*},
    s3/.style={col3, mark=triangle*},
    tfm/.style={dashed, mark options={solid, fill=white}},
    xz/.style={tfm},
    ref/.style={black, densely dotted, mark options={solid, fill=white}},
    bp/.style={ref, mark=x},
    nms/.style={ref, mark=+},
    osd/.style={ref, mark=square},
    membp/.style={ref, mark=pentagon},
    relay/.style={ref, mark=triangle},
    relayxyz/.style={ref, mark=diamond},
    err/.style={table/y error minus=em, table/y error plus=ep, error bars/.cd, y dir=both, y explicit, error bar style=solid},
}

\theoremstyle{definition}
\newtheorem{definition}{Definition}
\newtheorem{remark}{Remark}
\newtheorem{lemma}{Lemma}
\newtheorem{proposition}{Proposition}
\newtheorem{theorem}{Theorem}
\newtheorem{corollary}{Corollary}

\begin{document}

\title{Stochastic Decoding of Quantum LDPC Codes}

\author{Zhengyu Cai}
\email{zhengyu.cai@mail.mcgill.ca}
\affiliation{Department of Electrical \& Computer Engineering, McGill University, Montr\'eal, Qu\'ebec, Canada}
\affiliation{Mila -- Quebec AI Institute, Montr\'eal, Qu\'ebec, Canada}

\author{Marvin R{\"u}benacke}
\email{marvin.ruebenacke@mcgill.ca}
\affiliation{Department of Electrical \& Computer Engineering, McGill University, Montr\'eal, Qu\'ebec, Canada}

\author{Warren J. Gross}
\email{warren.gross@mcgill.ca}
\affiliation{Department of Electrical \& Computer Engineering, McGill University, Montr\'eal, Qu\'ebec, Canada}
\affiliation{Mila -- Quebec AI Institute, Montr\'eal, Qu\'ebec, Canada}

\begin{abstract}
Stochastic low-density parity-check (LDPC) decoding has traditionally been developed as a low-complexity approximation of belief propagation (BP). We introduce flat tracking forecast memory (FTFM) for stochastic decoders, reversing that presumed relationship: a stochastic decoder with one-bit messages can substantially outperform BP in decoding quantum low-density parity-check (qLDPC) codes. 
We show that a tree-based tracking forecast memory (TFM) variable node, in its best arrangement, is equivalent to a single equality check between the current majority and the previous output, and therefore, the forest of trees can be replaced by one shared count.
The collapse also enables a factorized forecast memory that learns from the check messages alone, separately from the channel prior, and keeps learning even during conflicts.
In circuit-level quantum memory experiments on the rotated Surface, Gross, and Two-Gross codes, the proposed decoder reduces logical error rates relative to BP by up to four orders of magnitude and matches or surpasses Relay-BP. 
This performance is achieved through stochastic message passing alone, extending node-level parallelism to arbitrarily many independent decoding attempts.
These results establish stochastic decoding as a new decoding paradigm for quantum error correction.

\end{abstract}
\keywords{Quantum LDPC codes, stochastic decoding, tracking forecast memory, quantum error correction.}
\maketitle
\begin{acronym}
\acro{ASIC}{application-specific integrated circuit}
\acro{BER}{bit error rate}
\acro{BP}{belief propagation}
\acro{CMOS}{complementary metal-oxide-semiconductor}
\acro{CSS}{Calderbank--Shor--Steane}
\acro{EM}{edge memory}
\acroplural{EM}[EMs]{edge memories}
\acro{FER}{frame error rate}
\acro{fFTFM}{factorized flat tracking forecast memory}
\acro{FPGA}{field-programmable gate array}
\acro{FTFM}{flat tracking forecast memory}
\acro{GARI}{graph augmentation and rewiring for inference}
\acro{LDPC}{low-density parity-check}
\acro{LER}{logical error rate}
\acro{MTFM}{majority-based tracking forecast memory}
\acroplural{MTFM}[MTFMs]{majority-based tracking forecast memories}
\acro{nMS}{normalized min-sum}
\acro{OSD}{ordered-statistics decoding}
\acro{qLDPC}{quantum low-density parity-check}
\acro{QEC}{quantum error correction}
\acro{SNR}{signal-to-noise ratio}
\acro{TFM}{tracking forecast memory}
\acroplural{TFM}[TFMs]{tracking forecast memories}
\acro{WiMAX}{Worldwide Interoperability for Microwave Access}
\acro{NDS}{noise-dependent scaling}
\acro{DEM}{detector error model}
\end{acronym}

\section{Introduction}
\label{sec:introduction}

\Ac{QEC} is a prerequisite for fault-tolerant quantum computing~\cite{devitt2013quantum,terhal2015quantum,battistel2023real}.
It repeatedly measures stabilizers and relies on a classical decoder to infer corrections from the resulting syndromes.
This decoder must be accurate enough to preserve the logical information and fast enough to keep up with syndrome extraction, since any delay accumulates into a backlog~\cite{terhal2015quantum,battistel2023real}.

\Ac{qLDPC} codes have emerged as a promising way to reduce the physical-qubit overhead of \ac{QEC}~\cite{bravyi2024high,kovalev2013quantum,tillich2013quantum,breuckmann2021quantum,tremblay2022constant}.
Their decoding, however, remains a major challenge~\cite{muller2025improved}.
\Ac{BP} is the natural starting point for decoding \ac{qLDPC} codes.
Its local message updates exploit the sparsity of the check matrix and parallelize well in hardware, which made it the standard decoder for classical \ac{LDPC} codes~\cite{gallager1962low,mackay1999good,richardson2001capacity,kschischang2001factor}.

On quantum codes, however, plain \ac{BP} performs much worse.
Due to degeneracy, distinct error patterns have the same syndrome and the same effect on the logical qubits.
Together with the short cycles that the Tanner graphs of quantum codes inevitably contain, this causes \ac{BP} to oscillate or fail to converge~\cite{poulin2008iterative,kuo2022exploiting,raveendran2021trapping,chytas2024enhanced}.
Competitive \ac{BP}-based decoders therefore employ additional methods to mitigate these shortcomings.
The first is post-processing, where \ac{OSD} and related search methods recover a valid correction when \ac{BP} fails~\cite{valls2021syndrome,bascones2025design}.
The second is injected randomness and memory, which steer the iterations away from failing trajectories.
Memory-augmented \ac{BP} modifies the iterative dynamics~\cite{chen2025improved,chytas2025enhanced}, Relay-BP chains multiple decoding legs with disordered memory strengths and reaches very low \acp{LER} under circuit-level noise~\cite{muller2025improved}, and \ac{GARI} removes harmful short cycles combined with an ensemble of randomized layered decoders~\cite{maan2026decoding,bascones2026scalable}.

Stochastic decoding offers randomness and memory by construction.
Stochastic decoders represent probabilities by random binary streams of one-bit messages that are updated with simple logic and local memory~\cite{gaudet2003iterative,tehrani2006stochastic,tehrani2008fully}.
For classical \ac{LDPC} codes, edge memories and later \acp{TFM} prevented these streams from latching~\cite{tehrani2008fully,tehrani2009tracking,tehrani2011tracking}. 
Majority-based \acp{TFM} reduced the memory further~\cite{tehrani2010majority}, and \ac{FPGA} and \ac{ASIC} implementations demonstrated compact, fast, and energy-efficient decoders~\cite{tehrani2007area,lee2015stochastic,zhang2019stochastic,zhou2025shared}.
Throughout this development, stochastic decoding was designed as a low-cost approximation of \ac{BP}, with \ac{BP} as the accuracy target.
For quantum codes, where \ac{BP} itself needs added randomness, a decoder that is random to begin with is a natural candidate.

Existing stochastic architectures, however, are not ready for this role.
They organize each high-degree variable node as trees of two-input subnodes; with a separate tree for every outgoing edge.
A subnode whose two inputs agree passes that bit on to its parent and updates its local memory.
When the inputs disagree, the subnode enters a hold and emits the bit from this memory instead.
On the degenerate graphs of quantum codes, conflicting check messages are common, resulting in many outputs being produced from memory rather than from the current inputs.
Their accuracy then depends on the precision of these memories, and since a memory is updated only when its inputs agree, it stops learning during exactly the conflicts in which it is consulted.
The replicated trees also add cost, as their total number of subnodes grows quadratically with the variable-node degree.
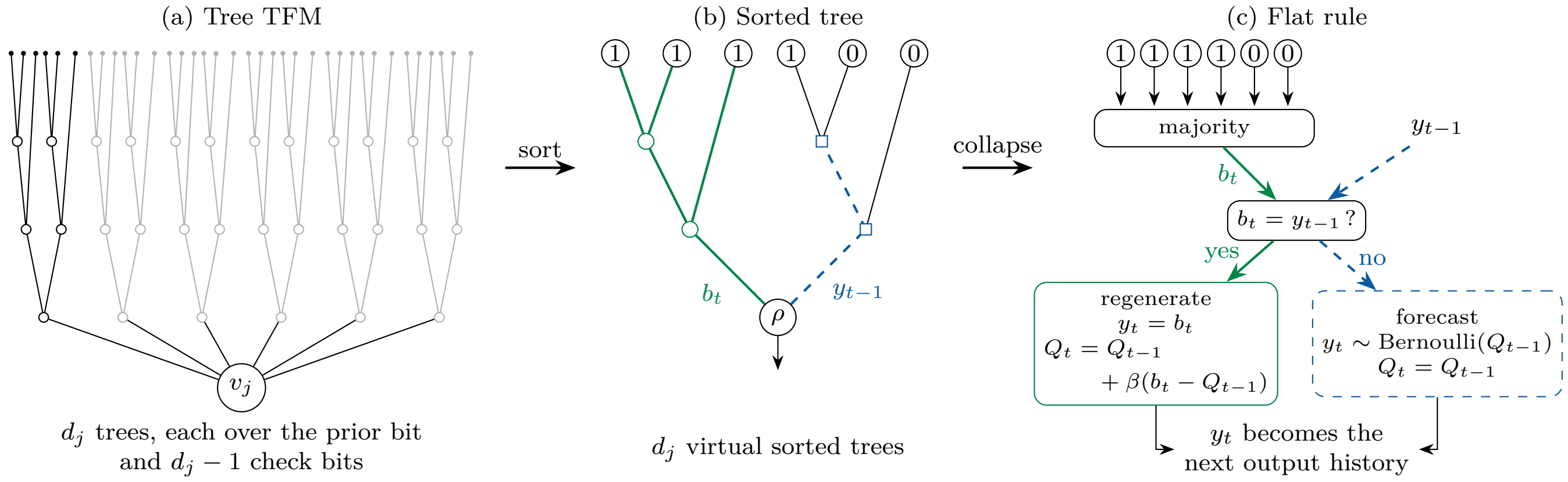
\begin{figure*}[t]
    \centering
    \begin{tikzpicture}[
  font=\footnotesize,
  >=Stealth,
  inner/.style={circle, draw, fill=white, inner sep=1.8pt},
  node/.style={circle, draw, fill=white, inner sep=1.1pt},
  leaf/.style={circle, draw, fill=white, inner sep=0.75pt},
  maj/.style={majority, thick},
  hist/.style={history, thick, dashed},
  box/.style={draw, rounded corners, align=center, inner sep=3pt, font=\scriptsize},
]

\node at (3,0.4) {(a) Tree TFM};
\node[circle, draw, inner sep=2pt] (j) at (3,-3.8) {$v_j$};
\foreach \x/\c [count=\i] in {0.75/black,1.65/black!30,2.55/black!30,3.45/black!30,4.35/black!30,5.25/black!30} {
  \begin{scope}[draw=\c, fill=\c]
    \draw (\x,-3) -- (\x-0.2,-2) -- (\x-0.3,-1) -- (\x-0.37,0)
          (\x-0.3,-1) -- (\x-0.23,0)
          (\x-0.2,-2) -- (\x-0.09,0)
          (\x,-3) -- (\x+0.2,-2) -- (\x+0.09,-1) -- (\x+0.02,0)
          (\x+0.09,-1) -- (\x+0.16,0)
          (\x+0.2,-2) -- (\x+0.36,0);
    \foreach \dx/\y in {-0.2/-2,0.2/-2,-0.3/-1,0.09/-1}
      \node[node, draw=\c] at (\x+\dx,\y) {};
    \node[node, draw=\c] (root\i) at (\x,-3) {};
    \foreach \dx in {-0.37,-0.23,-0.09,0.02,0.16,0.36}
      \fill (\x+\dx,0) circle (0.8pt);
  \end{scope}
  \draw (root\i) -- (j);
}
\node[align=center] at (3,-4.5) {$d_j$ trees, each over the prior bit\\and $d_j-1$ check bits};

\draw[->, thick] (6.0,-1.3) -- node[above] {sort} (6.8,-1.3);

\node at (9.1,0.4) {(b) Sorted tree};
\coordinate (rho) at (9.1,-3);
\coordinate (p)   at (8.1,-2);
\coordinate (pp)  at (7.6,-1);
\coordinate (m)   at (10.1,-2);
\coordinate (mm)  at (9.6,-1);
\draw[->] (rho) -- (9.1,-3.6);
\draw[maj] (rho) -- node[below left] {$b_t$} (p);
\draw[hist] (rho) -- node[below right] {$y_{t-1}$} (m);
\draw[maj] (p) -- (pp) (pp) -- (7.25,0) (pp) -- (7.95,0) (p) -- (8.65,0);
\draw[hist] (m) -- (mm);
\draw (mm) -- (9.25,0) (mm) -- (9.95,0) (m) -- (10.65,0);
\node[inner] at (rho) {$\rho$};
\foreach \c in {p,pp} \node[inner, draw=majority] at (\c) {};
\foreach \c in {m,mm} \node[inner, draw=history, rectangle] at (\c) {};
\foreach \x/\b in {7.25/1,7.95/1,8.65/1,9.25/1,9.95/0,10.65/0}
  \node[leaf] at (\x,0) {$\b$};

\node[align=center] at (9.1,-4.5) {$d_j$ virtual sorted trees};

\draw[->, thick] (11.2,-1.3) -- node[above] {collapse} (12.0,-1.3);

\node at (15.0,0.4) {(c) Flat rule};
\node[box, minimum width=2.5cm] (mj) at (13.95,-0.85) {majority};
\foreach \x/\b in {13.0/1,13.38/1,13.76/1,14.14/1,14.52/0,14.9/0} {
  \node[leaf] (in) at (\x,0) {$\b$};
  \draw[->] (in) -- (\x,-0.6);
}
\node (r) at (16.6,-0.85) {$y_{t-1}$};
\node[box] (eq) at (15.0,-1.9) {$b_t=y_{t-1}$\,?};
\draw[->, maj] (mj) -- node[left] {$b_t$} (eq);
\draw[->, hist] (r) -- (eq);

\node[box, draw=majority, minimum height=3.8em] (reg) at (13.4,-3.3)
  {regenerate\\$y_t=b_t$\\$\begin{aligned}Q_t&=Q_{t-1}\\&\quad+\beta(b_t-Q_{t-1})\end{aligned}$};
\node[box, draw=history, dashed, minimum height=3.8em] (fc) at (16.6,-3.3)
  {forecast\\$y_t\sim\operatorname{Bernoulli}(Q_{t-1})$\\$Q_t=Q_{t-1}$};
\draw[->, maj] (eq) -- node[left,yshift=2pt] {yes} (reg);
\draw[->, hist] (eq) -- node[right,yshift=2pt] {no} (fc);

\node[align=center] (out) at (15.0,-4.5) {$y_t$ becomes the\\next output history};
\draw[->] (reg.south) |- (out.west);
\draw[->] (fc.south) |- (out.east);
\end{tikzpicture}
    \caption{From recursive Tree \ac{TFM} to Flat \ac{TFM} using the example of a degree $d=6$ variable node. (a) Replicated edge-local combine trees. (b) Recursive sorting confines potential holds to one mixed path. (c)
    Flat \ac{TFM} replaces sorting by a shared majority vote compared against history.}
    \label{fig:flat}
\end{figure*}
In this work, we introduce \emph{flat tracking forecast memory} (FTFM)\acused{FTFM}, a variable-node architecture for stochastic decoders that addresses these problems.
We show that an optimally sorted \ac{TFM} tree collapses to a flat rule that compares the current majority with the previous output, and that this rule lets the memory keep learning from the incoming check messages even during conflicts.
We evaluate \ac{FTFM} on classical and quantum codes, and we study its real-time feasibility.

\newpage

Our main contributions are:
\begin{itemize}
    \item We show that the recursive variable-node trees of conventional \ac{TFM} collapse to a single comparison between the current majority and the previous output, which replaces the replicated trees with one shared count, as illustrated in \Cref{fig:flat}.

    \item We derive a factorized memory-learning rule from this collapse that keeps learning from the check messages even during disagreement.

    \item We present, to our knowledge, the first competitive stochastic decoder for \ac{qLDPC} codes. It reduces the \ac{LER} of \ac{BP} by up to four orders of magnitude and matches or outperforms Relay-BP on rotated Surface, Gross, and Two-Gross code memories.

\end{itemize}

\section{Background}
\label{sec:background}
Quantum error correction protects logical information by repeatedly measuring stabilizers and using the syndrome data to infer a correction~\cite{steane1996multiple,steane1996error,gottesman1998theory,devitt2013quantum}. In the binary setting considered here, a decoding instance is specified by a check matrix $\boldsymbol H\in\mathbb F_2^{M\times N}$, a logical-observable matrix $\boldsymbol A\in\mathbb F_2^{K\times N}$, and a vector of prior probabilities $\boldsymbol p=(p_1,\ldots,p_N)\in[0,1]^N$,
where the $N$ columns correspond to error patterns, the $M$ rows of $\boldsymbol H$ correspond to measured detectors or parity checks, and the $K$ rows of $\boldsymbol A$ specify the tracked logical observables~\cite{gidney2021stim,ott2025decision,muller2025improved}. 

Let $\boldsymbol{\mathsf E}\in\mathbb F_2^N$ denote the random variable corresponding to the unknown error pattern, where $\mathsf E_j=1$ means that fault location $j$ occurred. Assuming independent faults, the probability of an error pattern is
\begin{equation}
\Pr(\boldsymbol{\mathsf E}=\boldsymbol e)
=\prod_{j=1}^{N}p_j^{e_j}(1-p_j)^{1-e_j}.
\end{equation}
The measured syndrome is
\begin{equation}
\boldsymbol\sigma=\boldsymbol H\boldsymbol e\in\mathbb F_2^M,
\end{equation}
and the logical action induced by $\boldsymbol e$ is $\boldsymbol A\boldsymbol e\in\mathbb F_2^K$.

A classical decoder takes the column priors $\boldsymbol{p}$ and the measured syndrome $\boldsymbol\sigma$, and returns an estimated correction $\hat{\boldsymbol e}\in\mathbb F_2^N$. A valid correction should reproduce the observed syndrome:
\begin{equation}
\boldsymbol H\hat{\boldsymbol e}=\boldsymbol\sigma.
\end{equation}
However, decoding success is not the same as exact recovery of $\boldsymbol e$. For a quantum code, many distinct error patterns can have the same syndrome, and some of them are logically equivalent~\cite{devitt2013quantum,poulin2008iterative,kuo2022exploiting}. The correction succeeds when the residual error $\boldsymbol e+\hat{\boldsymbol e}$ has trivial logical action:
\begin{equation}
\boldsymbol A(\boldsymbol e+\hat{\boldsymbol e})=\boldsymbol 0.
\end{equation}
Equivalently, $\boldsymbol e$ and $\hat{\boldsymbol e}$ belong to the same logical coset.

The binary matrix $\boldsymbol H$ defines a Tanner graph~\cite{tanner1981recursive}, a bipartite graph where each column of $\boldsymbol H$ defines a variable node, each row defines a check node, and an edge connects variable node $j$ to check node $i$ whenever $H_{ij}=1$. We write $\mathcal N(i)$ for the set of variable nodes adjacent to check node $i$, and $\mathcal N(j)$ for the set of check nodes adjacent to variable node $j$, whose degree is $d_j=|\mathcal N(j)|$. In this graph, each unsatisfied check is adjacent to an odd number of faulty variable nodes, and decoding amounts to finding a likely set of variable nodes that reproduces the measured syndrome~\cite{kschischang2001factor,poulin2008iterative}.

\subsection{Stochastic Decoding}
\label{subsec:stochastic-decoding}
Stochastic decoding represents probabilities by random binary streams~\cite{tehrani2008fully}. For each variable node $j$, the prior probability $p_j$ is represented by independent Bernoulli samples
\begin{equation}
x_j^{(t)}\sim\operatorname{Bernoulli}(p_j),
\qquad t=0,1,2,\ldots,
\end{equation}
so that the empirical fraction of ones in the stream approaches $p_j$ as the number of decoding cycles grows. 
Because the streams circulate through cycles of the Tanner graph, they can become correlated, and a group of nodes may lock into a fixed state in which their outputs stop switching.
This effect, called latching, stalls decoding and is most likely when the priors are strongly biased~\cite{tehrani2006stochastic,tehrani2008fully}.
Stochastic decoders mitigate latching with \ac{NDS}, which scales the log-likelihood ratio of each prior~\cite{tehrani2006stochastic,tehrani2008fully,tehrani2010majority}.
For an error probability $p_j'$ specified by the noise model, its log-likelihood ratio is scaled and converted back to the probability
\begin{equation}
p_j =
\frac{1}{1+\exp\left(
s\log\frac{1-p_j'}{p_j'}
\right)},
\end{equation}
where $s>0$ controls the strength of the prior. Choosing $s<1$ weakens the prior toward $1/2$, increasing stochastic variability and allowing competing check evidence to influence decoding more readily. Conversely, $s>1$ strengthens the prior, while $s=1$ preserves the nominal probability.

A decoding cycle exchanges one stochastic bit in each direction along every edge of the Tanner graph, with the check-node update followed by the variable-node update. Let $m_{j\to i}^{(t)}\in\{0,1\}$ denote the message sent from variable node $j$ to check node $i$ in cycle $t$, and let $m_{i\to j}^{(t)}\in\{0,1\}$ denote the message sent in the reverse direction. Messages and state variables indexed by $t$ are those produced or stored after the corresponding update in cycle $t$. The variable-to-check messages are initialized from the prior streams~\cite{tehrani2008fully}:
\begin{equation}
m_{j\to i}^{(0)}=x_j^{(0)},\qquad i\in\mathcal N(j).
\end{equation}
Subsequent decoding cycles are indexed by $t\ge1$.

\paragraph{Check-Node Update.}
The check-node update is an XOR parity operation~\cite{tehrani2008fully}. In cycle $t$, check node $i$ uses the variable-to-check messages from cycle $t-1$ and sends to variable node $j$
\begin{equation}
m_{i\to j}^{(t)}=\sigma_i\oplus
\bigoplus_{j'\in\mathcal N(i)\setminus\{j\}}
m_{j'\to i}^{(t-1)}.
\end{equation}
Thus, $m_{i\to j}^{(t)}$ is the value that would satisfy check $i$, given the incoming messages from all other neighboring variable nodes.

For two independent stochastic inputs with probabilities $P_a$ and $P_b$, the XOR output has probability~\cite{tehrani2008fully}
\begin{equation}
P_{a\oplus b} = P_a(1-P_b)+P_b(1-P_a),
\end{equation}
which is exactly the probability of odd parity.

\paragraph{Variable-Node Update.}
The variable node combines the prior bit with extrinsic messages from neighbouring checks~\cite{kschischang2001factor,tehrani2008fully}. For the outgoing edge $j\to i$, its stochastic update produces $m_{j\to i}^{(t)}$ from the fresh prior bit $x_j^{(t)}$ and the check messages $m_{i'\to j}^{(t)}$ for $i'\in\mathcal N(j)\setminus\{i\}$.

An elementary stochastic variable node has two modes~\cite{tehrani2008fully,tehrani2009tracking}. In a \emph{regular} state, the relevant input bits agree, and the node emits a new regenerative bit. In a \emph{hold} state, the relevant input bits disagree, and no new regenerative bit is produced; the outgoing bit is then supplied by the node's memory mechanism described below.

For the elementary degree-$3$ variable node with two independent input streams of probabilities $P_a$ and $P_b$, the steady-state output probability is~\cite{tehrani2008fully}
\begin{equation}
P_{ab} = \frac{P_aP_b}{P_aP_b+(1-P_a)(1-P_b)}.
\end{equation}
This is the probability that the regenerative output is $1$, conditioned on agreement between the two input bits.

\paragraph{Soft Output and Hard Decision.}
To form the marginal bit $z_j^{(t)}$ at variable node $j$, the decoder applies the same variable-node rule to the prior bit $x_j^{(t)}$ and all adjacent check messages $m_{i\to j}^{(t)}$ for $i\in\mathcal N(j)$~\cite{kschischang2001factor,tehrani2010majority}.

The marginal bit is accumulated by a saturating up/down counter $C_j^{(t)}\in[-U,U]$ as
\begin{equation}
C_j^{(t)}=\operatorname{sat}_{[-U,U]}
\left(C_j^{(t-1)}+2z_j^{(t)}-1\right),
\end{equation}
with $C_j^{(0)}=0$~\cite{tehrani2008fully}. Thus, a $1$ increments the counter and a $0$ decrements it, subject to saturation at $\pm U$.

The hard decision $\hat e_j^{(t)}$ is $1$ for a positive counter and $0$ for a negative counter; a zero counter uses the chosen tie-breaking rule~\cite{tehrani2008fully}. At every iteration, the decoder forms the estimated error $\hat{\boldsymbol e}^{(t)}=(\hat e_1^{(t)},\ldots,\hat e_N^{(t)})$. If $\boldsymbol H\hat{\boldsymbol e}^{(t)}=\boldsymbol\sigma$, the decoder halts and outputs $\hat{\boldsymbol e}^{(t)}$. Otherwise, decoding continues until the maximum iteration budget is reached and falls back to a final hard decision with the fewest unsatisfied checks.

\paragraph{Hold States and Edge Memories.}
\label{subsec:mem}
The main difficulty in stochastic variable-node design is the hold state. A na\"ive high-degree variable node may require simultaneous agreement among many incoming bits before producing a regenerative output. As the node degree increases, this agreement becomes less frequent, making the decoder more vulnerable to latching caused by correlated messages~\cite{tehrani2008fully,tehrani2010majority}.

Standard stochastic decoders reduce this problem in two ways. First, high-degree variable nodes are built from low-degree stochastic subnodes. Second, an \ac{EM}, realized as a shift register, is attached to each outgoing variable-node edge. During a regular state, the new regenerative bit is shifted into the \ac{EM}. During a hold state, the \ac{EM} is not updated; instead, a stored bit is selected, typically using a pseudo-random address, and emitted on the edge. This re-randomizes the stream and helps decorrelate messages, but it requires explicit memory on each outgoing edge~\cite{tehrani2008fully,tehrani2009tracking}.

\subsection{Tracking Forecast Memory}
\label{subsec:tfm}
A \acf{TFM} replaces the explicit bit history of an \ac{EM} with a compact probability estimate~\cite{tehrani2009tracking,tehrani2010majority}. We describe the \ac{TFM} of a single outgoing edge $j\to i$. In cycle $t$, the variable-node update combines the check messages $m^{(t)}$ with the prior bit $x_j^{(t)}$ and emits $y_t=m_{j\to i}^{(t)}$. Let $Q_{t-1}\in[0,1]$ and $Q_t\in[0,1]$ denote the stored probability before and after this update, respectively, $\beta\in(0,1)$ the learning rate, and $b_t\in\{0,1\}$ the regenerative bit produced in a regular state.

In a regular state, the \ac{TFM} emits $y_t=b_t$ and updates the probability:
\begin{equation}
Q_t=Q_{t-1}+\beta(b_t-Q_{t-1}).
\end{equation}
This update tracks the recent bias of the outgoing stochastic stream.

In a hold state, no regenerative bit is available, hence the \ac{TFM} state is frozen, $Q_t=Q_{t-1}$. Instead, it draws a forecast bit from the stored probability,
\begin{equation}
f_t\sim\operatorname{Bernoulli}(Q_{t-1}),
\end{equation}
and emits $y_t=f_t$. The \ac{TFM} therefore preserves stochastic switching during holds without storing a long shift-register history.

With constant $\beta$, the \ac{TFM} state is an exponentially weighted average of past regenerative bits, whose weights decay with the number of subsequent regular updates rather than with elapsed cycles~\cite{tehrani2009tracking,tehrani2010majority}.
When $\beta$ is dyadic, multiplication by $\beta$ can be implemented by adders and shifters, giving a hardware-efficient replacement for \acp{EM}~\cite{tehrani2009tracking,tehrani2010majority}.
It should be noted that only the root carries a \ac{TFM} state, while every internal edge retains its internal memory but at a far smaller width, usually 1-bit.

\section{Flat Tracking Forecast Memory}
\subsection{Optimal Leaf Grouping in Recursive TFM Nodes}
A recursive \ac{TFM} variable node is a binary tree of two-input subnodes whose leaves are the node's input bits, i.e., the prior bit and the incoming check messages.
Each subnode passes a single bit to its parent. Therefore, the parent cannot tell how many of the leaves below agreed with that bit.
Whether a subnode regenerates or falls back on its memory therefore depends on how the leaves are grouped.
We thus study how a recursive realization should group its leaves without relying on their internal memories.

For an $\ell$-leaf subtree, define the balanced child sizes
\begin{equation}
\ell^-:=
\left\lfloor\frac{\ell}{2}\right\rfloor,
\qquad
\ell^+:=
\left\lceil\frac{\ell}{2}\right\rceil.
\end{equation}

\begin{definition}[Recursively balanced tree]
Let $\mathcal T_\ell$ denote the set of recursively balanced binary trees with $\ell$ leaves, defined as follows.
$\mathcal T_1$ contains the single-leaf tree.
For $\ell\ge 2$, a binary tree belongs to $\mathcal T_\ell$ when its root children contain $\ell^-$ and $\ell^+$ leaves, in either orientation, and their subtrees belong to $\mathcal T_{\ell^-}$ and $\mathcal T_{\ell^+}$, respectively.
Every tree in $\mathcal T_\ell$ has height $\lceil\log_2\ell\rceil$.
\end{definition}

We restrict the analysis to $\mathcal T_\ell$, the minimum-height, recursively balanced trees used in recursive \ac{TFM} designs. Since each child passes one bit to its parent regardless of its size, an unequal split weights the leaves of the smaller child more heavily, whereas a balanced split limits this distortion to at most one leaf per level.

Let a mixed subtree contain $\ell_b$ copies of its strict-majority symbol $b$ and $\ell_{\bar b}$ copies of $\bar b$, so that $\ell=\ell_b+\ell_{\bar b}$, where
\begin{equation}
\ell_b>\ell_{\bar b}>0.
\end{equation}

The majority is called minimal when
\begin{equation}
\ell_b=\ell_{\bar b}+1.
\end{equation}
A minimal majority necessarily occurs in a subtree of odd size.

Call a subtree \emph{pure} if all its leaves carry the same symbol and \emph{mixed} otherwise.
The input is called \emph{unanimous} if the whole tree is pure.

\begin{definition}[Majority-preserving realization]
A recursively balanced realization is \emph{majority-preserving} if no mixed subtree with a strict majority is split into two pure children.
\end{definition}

For example, the subtree $aab$ may be split as $a\mid ab$ but not as $aa\mid b$.
The split $aa\mid b$ presents its parent with $a$ against $b$, which forces a hold and discards the majority of $a$.
Such a split exists only when the majority is minimal, i.e., $\ell_b=\ell_{\bar b}+1$.

If the majority is not minimal, at least one mixed child is unavoidable even without this restriction. Since $\ell_b>\ell^+$, both children must contain the majority symbol, and the minority leaves cannot form a pure child of their own.

For a mixed node $v$, let $\Phi(v)\in\{0,1,2\}$ denote its number of mixed children.
A realization is considered in its best arrangement if it minimizes $\Phi(v)$ at every mixed node $v$.

\begin{lemma}[Minimum continuation of a mixed subtree]
\label{lemma:minimumcont}
Let $v$ be a mixed subtree with $\ell$ leaves, whose children have the balanced sizes $\ell^-$ and $\ell^+$. Then the following statements hold:
\begin{enumerate}
\item If the leaves of $v$ are tied, the minimum of $\Phi(v)$ is zero.
\item If the leaves of $v$ have a strict majority, the minimum of $\Phi(v)$ over majority-preserving realizations is one.
\item Over all recursively balanced realizations, a subtree with a strict majority attains $\Phi(v)=0$ if and only if its majority is minimal; otherwise the minimum is one.
\end{enumerate}
\end{lemma}

\begin{proof}
Suppose first that the leaves of $v$ are tied.
Then $\ell$ is even and each symbol occurs $\ell/2$ times. Hence, placing all copies of one symbol in each child makes both children pure and gives $\Phi(v)=0$.

Now suppose that the leaves of $v$ have strict-majority symbol $b$, with $\ell_b>\ell_{\bar b}$.
If both children were pure, one would contain only $b$ and the other only $\bar b$.
Since the child sizes are $\ell^-$ and $\ell^+$ and $\ell_b>\ell_{\bar b}$, this requires $\ell_b=\ell^+$ and $\ell_{\bar b}=\ell^-$ with $\ell^+>\ell^-$, which holds only for odd $\ell$, where $\ell^+=\ell^-+1$.
Hence $\ell_b=\ell_{\bar b}+1$, i.e., the majority is minimal.
Conversely, if $\ell_b=\ell_{\bar b}+1$, placing all copies of $b$ in the child of size $\ell^+$ and all copies of $\bar b$ in the child of size $\ell^-$ produces two pure children.
Therefore, a subtree with a strict majority admits a pure--pure balanced split if and only if its majority is minimal.

Majority preservation excludes this pure--pure split. Every majority-preserving realization has $\Phi(v)\ge1$ for a strict-majority subtree.
Without this restriction, the same bound holds whenever the majority is not minimal.

It remains to show that $\Phi(v)=1$ is always attainable.
Since $\ell_b>\ell/2\ge\ell^-$, the child of size $\ell^-$ can be filled with copies of $b$ alone, and the remaining leaves form the other child
\begin{equation}
b^{\ell^-}\,\big|\,b^{(\ell_b-\ell^-)}\bar b^{\ell_{\bar b}}.
\end{equation}
The first child is pure, and the second is mixed because it contains at least one copy of $b$ and all $\ell_{\bar b}\ge1$ copies of $\bar b$.
Hence the minimum is exactly one in statement~2 and in the non-minimal case of statement~3, and zero in the minimal case of statement~3.
\end{proof}

\begin{definition}[Recursively sorted realization]
A recursively balanced, majority-preserving realization is recursively sorted when every mixed subtree is arranged as follows.
\begin{enumerate}
\item A tied subtree is divided into two opposite pure children.
\item A strict-majority subtree has one pure child containing only its local majority symbol. Every minority leaf and every remaining majority leaf are placed in the other, mixed child, which is recursively sorted.
\end{enumerate}
If both balanced child orientations satisfy this construction, either orientation may be used.
\end{definition}

\begin{theorem}[Optimality of recursive sorting]
For every binary input, a recursively sorted realization minimizes $\Phi(v)$ at every mixed subtree $v$ among all recursively balanced, majority-preserving realizations.

\end{theorem}

\begin{proof}
By \Cref{lemma:minimumcont}, the minimum is $\Phi(v)=0$ for a tied subtree and $\Phi(v)=1$ for a subtree with a strict majority.
Recursive sorting splits a tied subtree into two pure children and a strict-majority subtree into one pure child and one mixed child, and it therefore meets both bounds at the root.
The mixed child is itself recursively sorted, and the same argument applies to it.
By induction on the subtree size, the bounds are met at every mixed subtree.
\end{proof}

\begin{corollary}[Unique mixed path]
In every recursively sorted realization of a non-unanimous input, the mixed nodes form a single path that starts at the root, and every subtree off this path is pure.
\end{corollary}

\begin{proof}
Every ancestor of a mixed node is mixed, and by the theorem every mixed node has at most one mixed child. The mixed nodes therefore form a chain that descends from the root and ends at the lowest mixed node, whose children are both pure.
\end{proof}

Let $\rho$ denote the root, $y_t(v)$ the bit emitted by node $v$ at update $t$, and let $b_t$ denote the majority bit when one exists. We re-sort the leaves in every update and call the resulting realization \emph{dynamically sorted}. A memory tracks outputs produced by a fixed set of leaves. Below the root however, the leaf set of a node changes due to sorting, and a memory stored there would not track any fixed stream.

\noindent\textit{Sole-inheritance assumption.}
The internal nodes of a newly formed tree have no history of their own.
The only history whose leaf set never changes is that of the root.
We therefore assume that, in a dynamically sorted realization, the topmost disagreeing node inherits the root's memory $y_{t-1}(\rho)$.

\begin{proposition}[Rootward reduction]
In a dynamically sorted realization under the sole-inheritance assumption, for every non-unanimous input with a strict majority, the pure child of $\rho$ emits $b_t$ and the mixed child of $\rho$ emits $y_{t-1}(\rho)$.
\end{proposition}

\begin{proof}
Because the mixed path is strictly unique, its topmost disagreeing node is a hold and emits $y_{t-1}(\rho)$ through sole-inheritance. All nodes above it are regenerative, the mixed branch thus emits $y_{t-1}(\rho)$. Every node in the pure child agrees and outputs $b_t$.
\end{proof}

\begin{theorem}[Collapse of the sorted tree]
Consider an update of a dynamically sorted realization under the sole-inheritance assumption, with the root's memory available, and let $f_t\sim\operatorname{Bernoulli}(Q_{t-1})$. The root output is
\begin{equation}
y_t(\rho)=
\begin{cases}
b_t,&\text{unanimous input},\\
b_t,&\text{strict majority and }b_t=y_{t-1}(\rho),\\
f_t,&\text{otherwise},
\end{cases}
\end{equation}
the root \ac{TFM} state is updated as $Q_t=Q_{t-1}+\beta(b_t-Q_{t-1})$ in the first two cases and $Q_t=Q_{t-1}$ otherwise, and $y_t(\rho)$ becomes the history for the next update.
\end{theorem}

\begin{proof}
If the input is unanimous, every node receives two equal bits. The root thus regenerates $b_t$ and updates its state. If the input is tied, recursive sorting splits it into two pure children of opposite symbols. It then enters hold and emits $f_t$, and keeps its state. If the input is non-unanimous with a strict majority, the root receives $b_t$ from its pure child and $y_{t-1}(\rho)$ from its mixed child by the rootward-reduction proposition. It regenerates $b_t$ and updates its state when $b_t=y_{t-1}(\rho)$, and otherwise it is a hold, emits $f_t$, and keeps its state.
\end{proof}

\begin{remark}[Allowing pure--pure splits]
Without majority preservation, a mixed subtree can be split into two pure children exactly when its symbol counts differ by at most one, that is, when it is tied or has a minimal majority. Using this split whenever it is possible attains the unrestricted minimum of $\Phi(v)$ over $\mathcal T_\ell$. At the root, a minimal-majority input then arrives as two opposite pure children. It forecasts like a tie instead of being compared with $y_{t-1}(\rho)$.
\end{remark}

\subsection{Flattened Update and Factorized Learning}
\Cref{fig:flat} shows the process of collapsing the tree into the proposed \ac{FTFM}, which requires no sorting.
It applies the flat update rule to every outgoing edge and to the marginal of variable node $j$, with shared forecast draw across edges. For either output, we suppress its index and write $y_t=m_{j\to i}^{(t)}$ for an outgoing message or $y_t=z_j^{(t)}$ for the marginal bit. Each output maintains its own probability memory and previous output $y_{t-1}$. Its selected check messages are indexed by
\begin{equation}
\mathcal I=
\begin{cases}
\mathcal N(j)\setminus\{i\},&\text{for edge }j\to i,\\
\mathcal N(j),&\text{for the marginal}.
\end{cases}
\end{equation}
Let $q=|\mathcal I|$ and
\[
\kappa_t=\sum_{i'\in\mathcal I}m_{i'\to j}^{(t)}
\]
be the number of selected check messages equal to one.
Thus, $q=d_j-1$ for an edge and $q=d_j$ for the marginal. Together with the fresh prior bit $x_j^{(t)}$, the output receives $q+1$ inputs, of which $\kappa_t+x_j^{(t)}$ equal one.
Their strict-majority bit is
\begin{equation}
b_t=
\begin{cases}
1,&2\bigl(\kappa_t+x_j^{(t)}\bigr)>q+1,\\
0,&2\bigl(\kappa_t+x_j^{(t)}\bigr)<q+1.
\end{cases}
\end{equation}
The inputs are tied when $2\bigl(\kappa_t+x_j^{(t)}\bigr)=q+1$.

Following the flat update rule, the output is
\begin{equation}
y_t=
\begin{cases}
b_t,&\text{unanimous},\\
b_t,&\begin{array}[t]{@{}l@{}}
\text{strict majority and } b_t=y_{t-1},
\end{array}\\
f_t,&\text{otherwise}.
\end{cases}
\end{equation}
Here, unanimous means that all $q+1$ inputs agree, and $f_t$ is the forecast bit. Unanimous inputs regenerate directly; a strict majority regenerates when it agrees with the previous output; and a tie or a conflict invokes the forecast. At $t=1$ the marginal has no history, hence a strict majority is accepted immediately.

In ordinary \ac{FTFM}, the memory is the root \ac{TFM} state of the collapsed tree. It is updated as $Q_t=Q_{t-1}+\beta(b_t-Q_{t-1})$ whenever the output regenerates and remains unchanged otherwise. The forecast is sampled as $f_t\sim\operatorname{Bernoulli}(Q_{t-1})$.

Flattening, as a corollary, exposes the tally $\kappa_t$ immediately, whereas a recursive tree hides it behind its two root inputs.
\Ac{fFTFM} uses this count to train a memory on the check evidence alone, in every update and not only during regeneration:
\begin{equation}
\theta_t=
\begin{cases}
\theta_{t-1}+\beta(1-\theta_{t-1}),&2\kappa_t>q,\\
\theta_{t-1}-\beta\theta_{t-1},&2\kappa_t<q,\\
\theta_{t-1},&2\kappa_t=q,
\end{cases}
\qquad \theta_0=\tfrac12.
\end{equation}
The forecast combines the stored check probability from before the update with the fixed channel prior:
\begin{equation}
f_t\sim\operatorname{Bernoulli}\left(
\frac{p_j\theta_{t-1}}
{p_j\theta_{t-1}+(1-p_j)(1-\theta_{t-1})}
\right).\label{eq:factorrule}
\end{equation}
The check tally and prior therefore enter the forecast as separate factors. Adding the prior bit can at most turn a strict check majority into a tie. When the output regenerates $b_t$, the check majority must either be $b_t$ or a tie. Therefore the memory moves toward the regenerated bit or stays unchanged. This property makes flattening consequential for factorized learning, whereas a tree \ac{TFM} with separate check-side learning fails to function at all.

For $q=0$, the edge memory remains at $\theta_t=1/2$, meaning that both the prior and forecast reduce to $\operatorname{Bernoulli}(p_j)$. However, the forecast branch is in fact unreachable due to unanimity and, for small $p_j$, would almost always produce an output of zero. We therefore revise the conflict check to compare its sole incoming check message with its previous output; on disagreement, a new forecast is drawn from $\operatorname{Bernoulli}(p_j)$.

This feedback allows a rare prior sample to persist when supported by the check, stabilizing a locally consistent assignment. The same principle underlies EWAInit-BP~\cite{chen2025improved}, which incorporates the previous full marginal into the variable-node prior and thereby carries earlier check evidence into subsequent outgoing messages.

The marginal bit drives the counter of Sec.~\ref{subsec:stochastic-decoding}.
Counter ties may be broken into 0, 1 or failure. Here we consider breaking into 1, with the hard decision being
\begin{equation}
\hat e_j^{(t)}=
\begin{cases}
1,&C_j^{(t)}\ge0,\\
0,&C_j^{(t)}<0.
\end{cases}
\end{equation}

All outputs of node $j$ share the total input tally
\[
x_j^{(t)}+\sum_{i'\in\mathcal N(j)}m_{i'\to j}^{(t)},
\]
while each outgoing edge obtains its own tally by subtracting the bit of its destination check.

\begin{table*}[t]
\centering
\caption{Header specifies physical noise level $p$, rows specify \acf{NDS}, $d$ denotes variable-node degree.}
\label{tab:decoder-parameters}
\newcommand{\block}[1]{\midrule\multicolumn{4}{@{}l}{\textbf{#1}}}
\newcommand{\lightrule}{\arrayrulecolor{black!20}\midrule\arrayrulecolor{black}}
\newcommand{\dbeta}[2]{$\min(d{+}#1,#2)/16$}
\footnotesize
\setlength{\tabcolsep}{4pt}
\begin{tabular}{@{}lccc*{9}{c}@{}}
\toprule
Decoder & Edge $\beta$ & Marginal $\beta$ & TFM bits & \multicolumn{9}{c}{\Acf{NDS}} \\
\block{WiMAX (1056,528)} \\
\lightrule
TFM & $1/8$ &\\
FTFM & $1/8$ &\\
\block{Gross [[144,12,12]], code capacity} & 0.02 & 0.03 & 0.04 & 0.05 & 0.06 & 0.07 & 0.08 & 0.09 & 0.10 \\
\lightrule
TFM & $23/128$ & & 7 & 0.6625 & 0.775 & 0.85 & 0.8875 & 1.075 & 1.0875 & 1.1875 & 1.2625 & 1.3375 \\
FTFM & $15/256$ & & 7 & 0.455 & 0.55 & 0.575 & 0.8375 & 0.88 & 0.942 & 1.069 & 1.2 & 1.3125 \\
fFTFM & $3/32$ & $5/16$ & 7 & 0.425 & 0.525 & 0.625 & 0.7 & 0.75 & 0.846 & 0.9125 & 0.95 & 1.05 \\
\block{Surface [[121,1,11]], circuit level} & 0.001 & 0.002 & 0.003 & 0.004 & 0.005 \\
\lightrule
fFTFM & $5/8$ & $3/4$ & 16 & 1 & 1 & 1 & 1 & 1 \\
\block{Gross [[144,12,12]], circuit level} & 0.001 & 0.0015 & 0.002 & 0.003 & 0.004 & 0.005 \\
\lightrule
fFTFM& \dbeta{2}{9} & \dbeta{3}{9} & 16 & 0.6 & 0.65 & 0.9 & 1 & 1 & 1 \\
\block{Two-Gross [[288,12,18]], circuit level}
& 0.0025 & 0.003 & 0.0035 & 0.004 & 0.005 \\
\lightrule
fFTFM
& \multirow{2}{*}{\dbeta{4}{10}}
& \multirow{2}{*}{$15/16$}
& \multirow{2}{*}{16}
& 0.66 & 0.72 & -- & 0.93 & 1.12 \\
fFTFM-XYZ
& & &
& -- & -- & 0.98 & 1.13 & 1.2 \\

\bottomrule
\end{tabular}

\end{table*}

\textit{Complexity:}
Tree \ac{TFM} and \ac{FTFM} store the same \ac{TFM} memory, one $w$-bit state per outgoing edge.
They differ in the state and logic around it.
Each of the $d_j$ edge trees in Tree \ac{TFM} keeps a one-bit history at every intermediate node. A variable node then holds $d_j(d_j-1)$ history bits, while \ac{FTFM} keeps a single history bit per edge, $d_j$ in total.
The history memory therefore is reduced from $O(d_j^2)$ to $O(d_j)$.
The total memory saving is clear from these counts. For a degree-6 variable node with 7-bit memories, for example, the per-node edge state shrinks from 72 to 48 bits.
In terms of combinatorial logic, the $d_j(d_j-1)$ pairwise equality decisions of the replicated trees disappear. 
Instead, \ac{FTFM} counts the $d_j+1$ inputs once, and each edge subtracts the bit of its destination check and compares the result with the majority threshold.
The logic savings of the shared tally counter depend on its implementation.
We therefore leave a hardware study of \ac{FTFM} for future work.

\begin{figure}
    \centering
    \begin{tikzpicture}
\begin{axis}[
    title={WiMAX (1056,528)},
    xlabel={$E_\mathrm{b}/N_0$ (dB)},
    ylabel={Frame error rate},
    ymode=log,
    ymin=1e-5, ymax=1.5,
    xmin=.4,
    xmax=4.1,
    legend pos=south west,
    legend columns=2,
]

\addplot[tfm, s1, err] table {
x y em ep
0.5 1 0.007624 0
1 1 0.007624 0
1.5 1 0.003827 0
2 0.9945 0.004322 0.002426
2.5 0.9167 0.005577 0.005257
3 0.555 0.006897 0.006876
3.5 0.1317 0.002326 0.002361
4 0.01086 0.0003647 0.0003772
};
\addlegendentry{TFM, 5 bit}

\addplot[s1, err] table {
x y em ep
0.5 1 0.007624 0
1 1 0.007624 0
1.5 0.987 0.009114 0.005387
2 0.8615 0.01583 0.01445
2.5 0.3966 0.009547 0.009626
3 0.0572 0.003134 0.003304
3.5 0.004712 0.0004514 0.0004989
4 0.00079 9.435e-05 0.0001071
};
\addlegendentry{FTFM, 5 bit}

\addplot[tfm, s2, err] table {
x y em ep
0.5 1 0.007624 0
1 1 0.007624 0
1.5 0.966 0.01314 0.009569
2 0.739 0.01969 0.01878
2.5 0.2411 0.008283 0.008482
3 0.02136 0.001045 0.001098
3.5 0.0013 0.0001364 0.0001524
4 0.000163 2.317e-05 2.701e-05
};
\addlegendentry{TFM, 6 bit}

\addplot[s2, err] table {
x y em ep
0.5 1 0.007624 0
1 0.99 0.01319 0.005721
1.5 0.814 0.0253 0.0229
2 0.302 0.01973 0.02049
2.5 0.037 0.003525 0.003881
3 0.003586 0.0004164 0.0004709
3.5 0.0006708 9.59e-05 0.0001119
4 0.000124 1.999e-05 2.383e-05
};
\addlegendentry{FTFM, 6 bit}

\addplot[tfm, s3, err] table {
x y em ep
0.5 1 0.007624 0
1 0.99 0.01319 0.005721
1.5 0.868 0.02239 0.01958
2 0.3605 0.02076 0.02129
2.5 0.044 0.003848 0.004198
3 0.00175 0.0002406 0.0002789
3.5 0.0001625 3.857e-05 5.057e-05
4 2.533e-05 6.875e-06 9.436e-06
};
\addlegendentry{TFM, 7 bit}

\addplot[s3, err] table {
x y em ep
0.5 1 0.007624 0
1 0.964 0.02018 0.01311
1.5 0.735 0.02822 0.02642
2 0.231 0.01795 0.01898
2.5 0.0275 0.003028 0.003391
3 0.0019 0.0002514 0.0002897
3.5 0.0003531 5.937e-05 7.137e-05
4 6.267e-05 1.145e-05 1.401e-05
};
\addlegendentry{FTFM, 7 bit}

\addplot[bp] table {
0.5 1
1   0.9594
1.5 0.689
2   0.2059
2.5 0.02292
3   0.001477
3.5 6.104e-05
4   2.796e-06
};
\addlegendentry{BP-10}
\end{axis}
\end{tikzpicture}
    \begin{tikzpicture}
\begin{axis}[
    xlabel={$E_\mathrm{b}/N_0$ (dB)},
    ylabel={Bit error rate},
    ymode=log,
    ymin=1e-8, ymax=0.3,
    xmin=.4,
    xmax=4.1,
    legend pos=south west,
    legend columns=2,
]

\addplot[tfm, s1] table {
0.5 0.1213
1 0.1022
1.5 0.08291
2 0.06283
2.5 0.04053
3 0.01631
3.5 0.002541
4 9.931e-05
};
\addlegendentry{TFM, 5 bit}

\addplot[s1] table {
0.5 0.1241
1 0.1015
1.5 0.07612
2 0.04367
2.5 0.01215
3 0.0009427
3.5 1.694e-05
4 1.345e-06
};
\addlegendentry{FTFM, 5 bit}

\addplot[tfm, s2] table {
0.5 0.1148
1 0.09271
1.5 0.0678
2 0.0351
2.5 0.007662
3 0.0004069
3.5 5.24e-06
4 2.689e-07
};
\addlegendentry{TFM, 6 bit}

\addplot[s2] table {
0.5 0.1207
1 0.09135
1.5 0.04791
2 0.009964
2.5 0.0005947
3 1.572e-05
3.5 1.334e-06
4 2.263e-07
};
\addlegendentry{FTFM, 6 bit}

\addplot[tfm, s3] table {
0.5 0.1117
1 0.08613
1.5 0.0521
2 0.01442
2.5 0.001115
3 1.657e-05
3.5 2.604e-07
4 4.356e-08
};
\addlegendentry{TFM, 7 bit}

\addplot[s3] table {
0.5 0.1216
1 0.08854
1.5 0.0422
2 0.007457
2.5 0.000504
3 1.366e-05
3.5 1.311e-06
4 1.995e-07
};
\addlegendentry{FTFM, 7 bit}

\addplot[bp] table {
0.5 0.08583
1 0.04515
1.5 0.0128
2 0.001272
2.5 4.998e-05
3 1.678e-06
3.5 6.705e-08
4 2.521e-09
};
\addlegendentry{BP-10}

\end{axis}
\end{tikzpicture}
    \begin{tikzpicture}
\begin{axis}[
    xlabel={$E_\mathrm{b}/N_0$ (dB)},
    ylabel={Mean decoding cycles},
    ymin=0, ymax=750,
    xmin=.4,
    xmax=4.1,
    legend pos=south west,
    legend columns=2,
]

\addplot[tfm, s1] table {
0.5 700
1 700
1.5 700
2 697.6
2.5 663.6
3 480.6
3.5 213.1
4 89.81
};
\addlegendentry{TFM, 5 bit}

\addplot[s1] table {
0.5 700
1 700
1.5 696
2 655.7
2.5 456.1
3 210.9
3.5 102.1
4 61.18
};
\addlegendentry{FTFM, 5 bit}

\addplot[tfm, s2] table {
0.5 700
1 700
1.5 690.7
2 604.6
2.5 354.6
3 160.3
3.5 90.56
4 61.05
};
\addlegendentry{TFM, 6 bit}

\addplot[s2] table {
0.5 700
1 698.2
1.5 648.8
2 440
2.5 221.9
3 116.6
3.5 71.61
4 48.56
};
\addlegendentry{FTFM, 6 bit}

\addplot[tfm, s3] table {
0.5 700
1 698.3
1.5 660.3
2 457.9
2.5 222.9
3 121
3.5 79.66
4 56.56
};
\addlegendentry{TFM, 7 bit}

\addplot[s3] table {
0.5 700
1 690.9
1.5 620.2
2 396.2
2.5 195.9
3 104
3.5 65.61
4 45.36
};
\addlegendentry{FTFM, 7 bit}

\end{axis}
\end{tikzpicture}
    \caption{\Ac{FER}, \ac{BER}, and average iterations on the $(1056,528)$ \ac{WiMAX} \ac{LDPC} code for conventional Tree \ac{TFM} and the proposed \ac{FTFM} with 5-, 6-, and 7-bit \ac{TFM} states.}
    \label{fig:wimax}
\end{figure}
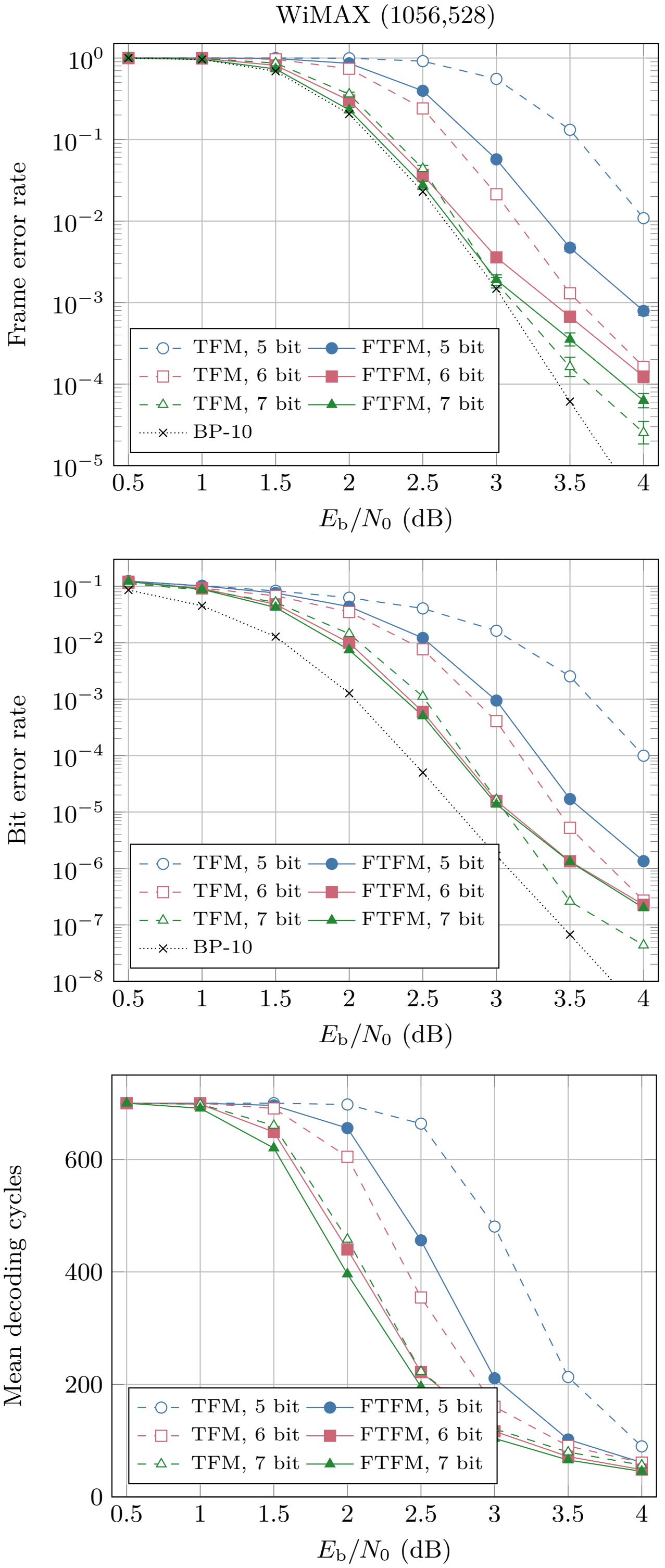

\label{sec:circuit_results}
\begin{figure}
    \centering
    \begin{tikzpicture}
\begin{axis}[
    title={Gross code [[144,12,12]] (code-capacity decoding)},
    xlabel={Crossover probability $p$},
    xticklabel style={/pgf/number format/.cd, fixed, fixed zerofill, precision=2},
    ylabel={Logical error rate},
    ymode=log,
    legend pos=south east,
    legend columns=1,
]

\addplot[nms] table {
0.02 0.00341
0.03 0.012
0.04 0.0346
0.05 0.0875
0.06 0.178
0.07 0.319
0.08 0.452
0.09 0.607
0.1 0.712
};
\addlegendentry{nMS \cite{chytas2025enhanced}}

\addplot[osd] table {
0.02 0.000298
0.03 0.003
0.04 0.0166
0.05 0.0589
0.06 0.136
0.07 0.273
0.08 0.414
0.09 0.549
0.1 0.687
};
\addlegendentry{BP-OSD-0 \cite{chytas2025enhanced}}

\addplot[tfm, s1] table {
0.02 0.0004921
0.03 0.00592
0.04 0.03127
0.05 0.09988
0.06 0.2174
0.07 0.3755
0.08 0.5426
0.09 0.6885
0.1 0.8062
};
\addlegendentry{Tree TFM}

\addplot[s2] table {
0.02 0.001027
0.03 0.008089
0.04 0.03508
0.05 0.09727
0.06 0.2014
0.07 0.3407
0.08 0.4985
0.09 0.6433
0.1 0.7627
};
\addlegendentry{FTFM}

\addplot[s3] table {
0.02 0.0003133
0.03 0.003294
0.04 0.01712
0.05 0.05717
0.06 0.1371
0.07 0.2605
0.08 0.4081
0.09 0.5639
0.1 0.6962
};
\addlegendentry{fFTFM}
\end{axis}
\end{tikzpicture}
    \begin{tikzpicture}
\begin{axis}[
    xlabel={Crossover probability $p$},
    xticklabel style={/pgf/number format/.cd, fixed, fixed zerofill, precision=2},
    ylabel={Mean decoding cycles},
    ymin=0,
    legend pos=south east,
]
\addplot[tfm, s1] table {
0.02 34.35
0.03 62.3
0.04 106
0.05 172.7
0.06 287.9
0.07 381.1
0.08 482.5
0.09 559.4
0.1 615.6
};
\addlegendentry{Tree TFM}

\addplot[s2] table {
0.02 12.47
0.03 25.06
0.04 62.08
0.05 111.6
0.06 195
0.07 296.7
0.08 400.2
0.09 489.3
0.1 559.7
};
\addlegendentry{FTFM}

\addplot[s3] table {
0.02 15.13
0.03 20.6
0.04 37.08
0.05 74.99
0.06 139.9
0.07 228.8
0.08 325.2
0.09 422.4
0.1 502.3
};
\addlegendentry{fFTFM}
\end{axis}
\end{tikzpicture}
    \caption{Code-capacity decoding of the $[[144,12,12]]$ Gross code under independent bit-flip noise with crossover probability $p$. Top: logical error rate for normalized min-sum, BP-OSD-0, Tree \ac{TFM}, \ac{FTFM}, and \ac{fFTFM}. Bottom: mean stochastic decoding cycles for all three \ac{TFM} variants.}
    \label{fig:gross-single}
\end{figure}
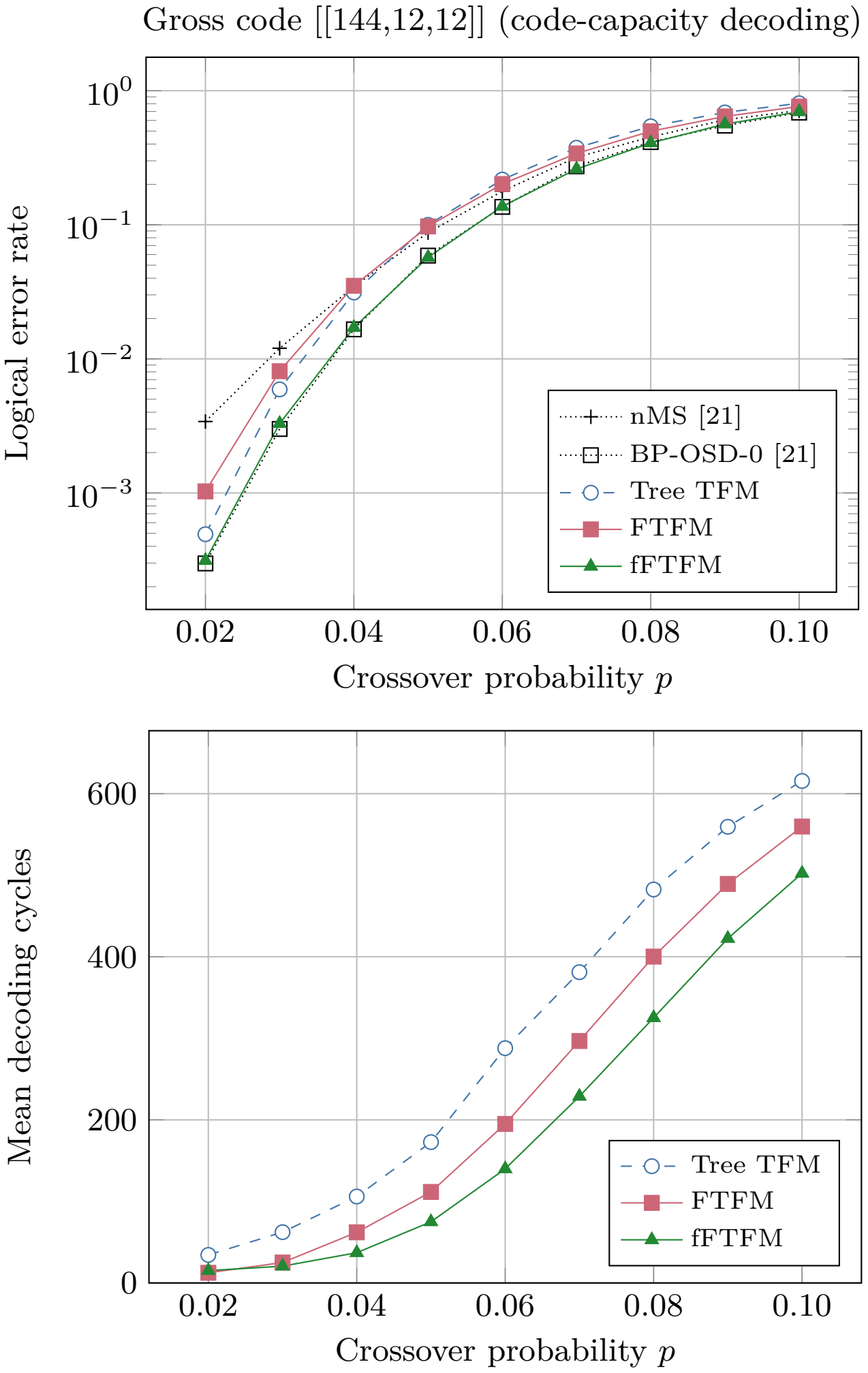

\subsection{Quantum Decoding and Ensembling}
\label{subsec:quantum-decoding}
For quantum decoding, the stochastic nature of \ac{FTFM} changes the role of auxiliary perturbation mechanisms. 
Deterministic \ac{BP} and min-sum decoders follow the same trajectory when the graph, observations, initialization, and update schedule are fixed. Multiple-attempt methods must therefore introduce trajectory diversity explicitly, for example through perturbed priors or messages~\cite{poulin2008iterative,muller2025improved,cai2026qdither}, or permutations \cite{koutsioumpas2025automorphism}.

\paragraph{Intrinsic Stochastic Exploration.}
The proposed \ac{FTFM} decoder performs up to $R$ independent decoding attempts, which can be executed serially or in parallel.
For a measured syndrome $\boldsymbol\sigma$ and fixed priors $\boldsymbol p$, each attempt starts from fresh prior and forecast samples, thus repeated attempts follow different trajectories.
An attempt stops at its first correction $\hat{\boldsymbol e}$ satisfying $\boldsymbol H\hat{\boldsymbol e}=\boldsymbol\sigma$ or at its cycle limit.
Decoding stops as soon as $S$ attempts have converged to (not necessarily different) valid corrections, or once all $R$ attempts have been used.
We denote this variant by \ac{FTFM}-$S$.
Among the set $\hat{\mathcal E}$ of valid corrections found, it returns the one with the lowest prior cost,
\begin{equation}
\hat{\boldsymbol e}=\arg\min_{\boldsymbol e\in\hat{\mathcal E}}\sum_{j=1}^{N}e_j\log\frac{1-p_j}{p_j}.
\label{eq:candidate-selection}
\end{equation}

\paragraph{Zero-Exit Burst.}
\label{subsec:zero-exit-burst}
The zero-exit burst speeds up decoding by pushing a variable node in the direction of its marginal counter instead of forecasting. When $C_j^{(t)}$ leaves zero except for the first time, the burst becomes active and every edge forecast at node $j$ emits $\mathds 1\{C_j^{(t)}>0\}$ instead of drawing from the memory. The burst ends when the first opposing marginal decision appears, or the counter reaches $\pm U$. 

Intuitively, and ideally, if the edge messages represent a valid correction, all incident checks must agree at each variable. Zero-exit burst aims to promote this agreement locally. Whenever the node's strict majority supports the counter direction, excluding one check input can at most produce a tie. Regenerative edge outputs therefore already agree with that direction, and aligning the forecasts makes all outgoing messages unanimous. A noninitial zero exit marks a commitment to the hard decisions; the first opposing marginal decision certifies the absence of a supporting strict majority. The burst therefore tries to accelerate decoding but may come at a cost of higher \ac{LER}.

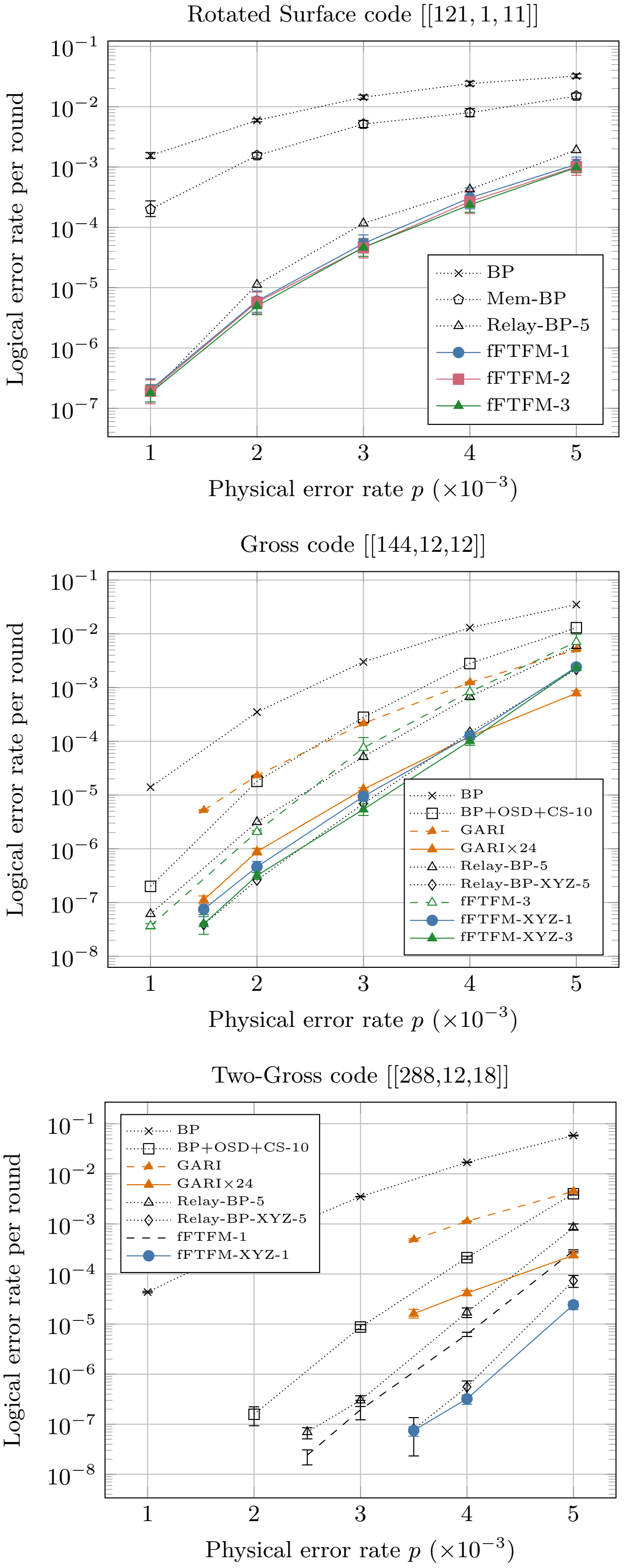
\begin{figure}
    \centering
    \begin{tikzpicture}
\begin{axis}[
    title={Rotated Surface code \([[121,1,11]]\)},
    xlabel={Physical error rate $p$ ($\times10^{-3}$)},
    ylabel={Logical error rate per round},
    ymode=log,
    legend pos=south east,
]
\addplot[bp, err] table {
x y em ep
1 0.001551 0.000156 0.000181
2 0.005933 0.000317 0.000343
3 0.01437 0.00109 0.00122
4 0.02419 0.002 0.00226
5 0.03226 0.00235 0.00261
};
\addlegendentry{BP}

\addplot[membp, err] table {
x y em ep
1 0.0002001 4.9e-05 7.44e-05
2 0.001551 0.000156 0.000181
3 0.005151 0.000625 0.000754
4 0.00796 0.00109 0.00134
5 0.01505 0.00155 0.0018
};
\addlegendentry{Mem-BP}

\addplot[relay] table {
x y em ep
1 1.757427e-07
2 1.12267e-05
3 0.0001168098
4 0.0004272805
5 0.001913973
};
\addlegendentry{Relay-BP-5}

\addplot[s1, err] table {
x y em ep
1 2.036362509e-07 7.624264532e-08 1.044998330e-07
2 5.999901000e-06 2.093937208e-06 2.797372102e-06
3 5.393202424e-05 1.628967115e-05 2.094943492e-05
4 3.088284091e-04 1.062459574e-04 1.411325254e-04
5 1.105711818e-03 2.914407745e-04 3.590622409e-04
};
\addlegendentry{fFTFM-1}

\addplot[s2, err] table {
x y em ep
1 1.927271724e-07 7.383779121e-08 1.021368760e-07
2 5.727183091e-06 2.038253832e-06 2.742527089e-06
3 4.605535354e-05 1.488154241e-05 1.955970973e-05
4 2.679840909e-04 9.814859216e-05 1.331851945e-04
5 1.006301818e-03 2.769496127e-04 3.448550179e-04
};
\addlegendentry{fFTFM-2}

\addplot[s3, err] table {
x y em ep
1 1.799999110e-07 5.240586924e-08 6.635702758e-08
2 4.954478227e-06 1.380205609e-06 1.728325638e-06
3 4.635780682e-05 1.328953724e-05 1.677204186e-05
4 2.362116905e-04 5.799800490e-05 7.052750691e-05
5 9.827869091e-04 1.786337090e-04 2.054519065e-04
};
\addlegendentry{fFTFM-3}
\end{axis}
\end{tikzpicture}
    \begin{tikzpicture}
\begin{axis}[
    title={Gross code [[144,12,12]]},
    xlabel={Physical error rate $p$ ($\times10^{-3}$)},
    ylabel={Logical error rate per round},
    ymode=log,
    legend columns=1,
    legend pos=south east,
    legend style={
        font=\tiny,
        row sep=-2pt,
        inner sep=2pt
    },
]
\addplot[bp] table {
1 1.4e-05
2 0.00035
3 0.003
4 0.013
5 0.035
};
\addlegendentry{BP}

\addplot[osd] table {
1 2e-07
2 1.8e-05
3 0.00028
4 0.0028
5 0.013
};
\addlegendentry{BP+OSD+CS-10}

\addplot[orange!85!black, dashed, mark=triangle*, err] table {
x y em ep
1.5 5.20614e-06 1.22782e-07 1.25723e-07
2   2.30746e-05 5.92866e-07 6.08355e-07
3   2.14444e-04 3.43253e-06 3.48812e-06
4   1.24250e-03 2.26274e-05 2.30448e-05
5   5.08333e-03 2.04652e-04 2.13092e-04
};
\addlegendentry{GARI}

\addplot[orange!85!black, solid, mark=triangle*, err] table {
x y em ep
1.5 1.12055e-07 1.80077e-08 2.11733e-08
2   8.87199e-07 1.17604e-07 1.34386e-07
3   1.28333e-05 8.39288e-07 8.96254e-07
4   1.23333e-04 7.12638e-06 7.55203e-06
5   7.83333e-04 8.02342e-05 8.89344e-05
};
\addlegendentry{GARI$\times$24}

\addplot[relay] table {
1 6.154411e-08
2 3.154306e-06
3 5.156224e-05
4 0.0006796176
5 0.005978325
};
\addlegendentry{Relay-BP-5}

\addplot[relayxyz] table {
1.5 3.924727e-08
2 2.615241e-07
3 6.924934e-06
4 0.000146283
5 0.002181699
};
\addlegendentry{Relay-BP-XYZ-5}

\addplot[xz, s3, err] table {
x y em ep
1 3.67e-8 0.43e-08 0.39e-8
2 2.067000000e-06 0.097e-06 0.093e-06
3 7.575757576e-05 2.982694930e-05 4.162139590e-05
4 8.333333333e-04 2.406671862e-04 3.039657880e-04
5 7.083333333e-03 2.173371119e-03 2.759887234e-03
};
\addlegendentry{fFTFM-3}

\addplot[s1, err] table {
x y em ep
1.5 7.500000000e-08 2.029447924e-08 2.535588556e-08
2 4.615384615e-07 1.004128368e-07 1.196924290e-07
3 9.416666667e-06 1.655927313e-06 1.904634379e-06
4 1.266666667e-04 1.932426686e-05 2.179409319e-05
5 2.413030625e-03 2.765803390e-04 3.029255144e-04
};
\addlegendentry{fFTFM-XYZ-1}

\addplot[s3, err] table {
x y em ep
1.5 4.000000000e-08 1.437124329e-08 1.951682235e-08
2 3.18e-07 4.8e-08 0.42e-07
3 5.416666667e-06 1.236168772e-06 1.487258040e-06
4 1.016666667e-04 1.723033114e-05 1.970910634e-05
5 2.342774771e-03 2.722034211e-04 2.985026433e-04
};
\addlegendentry{fFTFM-XYZ-3}

\end{axis}
\end{tikzpicture}
    \begin{tikzpicture}
\begin{axis}[
    title={Two-Gross code [[288,12,18]]},
    xlabel={Physical error rate $p$ ($\times10^{-3}$)},
    ylabel={Logical error rate per round},
    ymode=log,
    legend pos=north west,
    legend style={
        font=\tiny,
        row sep=-2pt,
        inner sep=2pt
    },
]
\addplot[bp, err] table {
x y em ep
1 4.355e-05 1.53e-06 1.52e-06
2 0.0004521 6.86e-06 6.96e-06
3 0.003506 1.95e-05 1.96e-05
4 0.01699 0.00014 0.000144
5 0.05836 0.00102 0.00103
};
\addlegendentry{BP}

\addplot[osd, err] table {
x y em ep
2 1.579e-07 6.45e-08 6.44e-08
3 8.739e-06 9.62e-07 9.59e-07
4 0.000212 1.49e-05 1.49e-05
5 0.004004 0.000209 0.000209
};
\addlegendentry{BP+OSD+CS-10}

\addplot[orange!85!black, dashed, mark=triangle*, err] table {
x y em ep
3.5 4.855556e-04 1.633206e-05 1.689287e-05
4   1.131111e-03 2.492888e-05 2.548647e-05
5   4.485714e-03 8.391440e-05 8.550486e-05
};
\addlegendentry{GARI}

\addplot[orange!85!black, solid, mark=triangle*, err] table {
x y em ep
3.5 1.611111e-05 2.959933e-06 3.562832e-06
4   4.166667e-05 4.775923e-06 5.359358e-06
5   2.365079e-04 1.925228e-05 2.089266e-05
};
\addlegendentry{GARI$\times$24}

\addplot[relay, err] table {
x y em ep
2.5 7.0e-08 1.9e-08 1.5e-08
3 3.0e-07 7.4e-08 7.0e-08
4 1.71e-05 3.6e-06 3.9e-06
5 8.45e-04 7.5e-05 1.55e-04
};
\addlegendentry{Relay-BP-5}

\addplot[relayxyz, err] table {
x y em ep
3.5 7.935e-08 5.61e-08 5.61e-08
4 5.556e-07 1.76e-07 1.76e-07
5 7.374e-05 1.97e-05 1.97e-05
};
\addlegendentry{Relay-BP-XYZ-5}

\addplot[xz, err] table {
x y em ep
2.5 2.41e-08 0.87e-08 0.66e-08
3 1.944e-07 7.17e-08 1.05e-07
4 6.235e-06 5.88e-07 6.47e-07
5 2.906e-04 1.27e-05 1.33e-05
};
\addlegendentry{fFTFM-1}

\addplot[s1, err] table {
x y em ep
3.5 7.5e-08 1.74e-08 1.43e-08
4 3.22e-07 0.72e-07 0.59e-07
5 2.43e-05 0.48e-05 0.41e-05
};
\addlegendentry{fFTFM-XYZ-1}

\end{axis}
\end{tikzpicture}
    \caption{Circuit-level logical error rate per round for the distance-11 rotated surface-code memory (top), distance-12 Gross-code memory (middle), and distance-18 Two-Gross-code memory (bottom). The benchmarks use IBM circuit models from  M\"uller et al.~\cite{muller2025improved}.}
    \label{fig:circuit_level}
\end{figure}

\section{Experimental Results}
\label{sec:experiments}
We first evaluate the proposed method on classical \ac{LDPC} and quantum code-capacity experiments to isolate the benefits of flattening and factorized memory learning. Then, we compare stochastic decoding to conventional \ac{BP} on circuit-level quantum-memory benchmarks across rotated surface, Gross, and Two-Gross codes.
We further benchmark against Relay-BP \cite{muller2025improved} and \ac{GARI} \cite{maan2026decoding}, two state-of-the-art \ac{BP}-based decoders, to establish competitiveness beyond the conventional \ac{BP} baseline. Learning rates, \ac{TFM} precision, and \ac{NDS} parameters used in the experiments are reported in \Cref{tab:decoder-parameters}.

\subsection{Classical LDPC Benchmark}
\label{sec:classical_results}
For the classical \ac{LDPC} scenario, we consider the IEEE 802.16 WiMAX code with length $n=1056$ and dimension $k=528$, which has variable-node degrees in $\{2,3,6\}$ and check-node degrees in $\{6,7\}$~\cite{ieee80216e,tehrani2008fully}. 
\Cref{fig:wimax} compares Tree \ac{TFM} and \ac{FTFM} with 5-, 6-, and 7-bit \ac{TFM} states at a single stochastic attempt with a 700-cycle limit.
Both map the received value $y_j$ of each bit to its prior with classical \ac{NDS}~\cite{tehrani2008fully},
\begin{equation}
p_j=\frac{1}{1+\exp\left(4\alpha \frac{y_j}{y_{\max}}\right)},
\end{equation}
where $y_{\max}=6$ is the range of the received values and $\alpha=3$. Both use the same check-node and stopping rules.
Each architecture was evaluated on $3.7\times10^6$ frames across the full sweep.
\Ac{BP} decoding with full floating-point precision and a maximum of $10$ iterations is also plotted as a baseline.

The advantage of flattening is clearest when the \ac{TFM} precision is low.
At an \ac{FER} of $10^{-2}$, \ac{FTFM} gains about $0.65$\,dB and $0.35$\,dB over Tree \ac{TFM} with 5- and 6-bit memories, respectively, and with 7-bit memories it comes within $0.05$\,dB of the \ac{BP} baseline.
The mean number of decoding cycles shifts by a similar amount in \ac{SNR}. Therefore, \ac{FTFM} needs about as many cycles as Tree \ac{TFM} at the same error rate but reaches that error rate at a lower \ac{SNR}.
Again we emphasize that \ac{FTFM} achieves this gain while avoiding the replicated recursive structures of Tree \ac{TFM} using a shared counting logic.

\subsection{Code-capacity decoding of the $[[144,12,12]]$ Gross code}
\Cref{fig:gross-single} evaluates the $[[144,12,12]]$ Gross code~\cite{bravyi2024high} for the code-capacity scenario with bit-flip noise for $0.02\le p\le0.10$.
Each qubit independently suffers an $X$ error with probability $p$, measurements are noiseless, and the decoder uses $\boldsymbol H=\boldsymbol H_Z$ with uniform priors $p_j=p$.
A simulated trial (shot) counts as a logical error if the decoder's estimate does not reproduce the syndrome, or if the residual $X$ error acts nontrivially on any of the 12 logical qubits.
All three stochastic decoders use $U=2$ for counter saturation, 7-bit \ac{TFM}, and a single decoding attempt ($R=1$) with a 700-cycle budget. We tuned each decoder separately and exhaustively through parameter sweeps, with parameters listed in \Cref{tab:decoder-parameters}.
As baselines, we show \ac{nMS} (normalization $0.875$, 50 iterations, flooding schedule) and BP-OSD-0 under the same noise model and failure criterion as~\cite[Fig.~7]{chytas2025enhanced}.
The BP stage of BP-OSD-0 is min-sum with adaptive normalization $1-2^{-\ell}$ in iteration~$\ell$ and at most $n=144$ iterations~\cite{roffe2020decoding}; with these settings, our simulations reproduce both baseline curves of~\cite[Fig.~7]{chytas2025enhanced}.

Throughout the considered range, \ac{fFTFM} has the lowest \ac{LER} among the stochastic decoders. At $p=0.02$, its \ac{LER} is approximately $3\times10^{-4}$, compared with $5\times10^{-4}$ for Tree \ac{TFM}, $10^{-3}$ for \ac{FTFM}, and $3\times10^{-3}$ for \ac{nMS}. Thus, \ac{fFTFM} improves the \ac{LER} on min-sum by about a factor of ten at this operating point and approaches the BP-OSD-0 curve without algebraic post-processing.

The accuracy gain also comes with lower decoding iterations. At $p=0.06$, \ac{fFTFM} uses approximately 140 cycles, compared with 195 for \ac{FTFM} and 285 for Tree \ac{TFM}, corresponding to reductions of about 28\,\% and 51\,\%, respectively. It has the lowest mean cycle count for $p\ge0.03$, and at $p=0.02$, the two \ac{FTFM} variants nearly coincide.

\subsection{Fault-Tolerant Quantum Memory}
All memory benchmarks use the corresponding Relay-BP circuits and detector-error models~\cite{muller2025improved}, simulated with Stim~\cite{gidney2021stim}.
The circuits of the distance-$11$ rotated surface code, Gross code and Two-Gross code contain 11, 12, and 18 noisy syndrome-extraction rounds, respectively, followed by a perfect round. The stochastic decoders use 16-bit \acp{TFM} and their marginal counters saturate at $U=6$.
The suffix $S$ in fFTFM-$S$ or fFTFM-XYZ-$S$ is the number of syndrome-valid candidates sought before returning the candidate with the maximum posterior probability.

\paragraph{Surface Code Memory.}
\label{sec:surface_results}
The circuit-level benchmark tests a distance-11 rotated surface code~\cite{dennis2002topological,kitaev2003fault,bravyi1998quantum,fowler2009high,fowler2012surface}, with Relay-BP-5 as the state-of-the-art BP-based reference~\cite{muller2025improved}.
The stochastic decoders use a maximum of $R=600$ attempts with 768 cycles each.
The parameter values are in Table~I; all surface-code configurations tested use unscaled priors.
In the top panel of \Cref{fig:circuit_level}, \mbox{fFTFM-1}, \mbox{fFTFM-2}, and \mbox{fFTFM-3} consistently outperform Relay-BP-5 across almost all noise levels while remaining significantly better than Mem-BP~\cite{chen2025improved}. At $p=0.002$ and $p=0.003$, fFTFM with just one solution sought has over $2\times$ lower \ac{LER} than Relay-BP-5, and the trend continues to hold at even higher noise levels. At $p=0.001$, fFTFM is about $8700\times$ better than \ac{BP}.

\paragraph{Gross Code Memory.}
The middle panel of \Cref{fig:circuit_level} shows separate XZ decoding and joint XYZ decoding of the $[[144,12,12]]$ Gross code~\cite{bravyi2024high,muller2025improved}. All decodings use a maximum of $R=600$ attempts with 768 cycles each. Relay-BP-5 and fFTFM-3 have comparable performance across almost all noise levels. At $p=0.002$, turning burst off gives a \ac{LER} of $(2.067\pm0.095)\times10^{-6}$ while enabling gives $(2.9\pm0.112)\times10^{-6}$ with a $31\,\%$ cycle reduction. At $p=0.001$, the same comparison gives $(3.67\pm0.41)\times10^{-8}$ for no burst and $(5.88\pm0.52)\times10^{-8}$ with $\sim 20\,\%$ fewer cycles for burst enabled, i.e., a trade-off in accuracy and speed. At alternative learning rates of $\min(d+4,8)/16$ for edges and 1 level higher for marginals, fFTFM-3 attains $3.91\times 10^{-8}$ \ac{LER} over 200 million shots. Slower learning rates of $\min(d+2,6)/16$ with \ac{NDS} of $0.54$ yield $3.33\times 10^{-8}$, suggesting a broad operating region.

XYZ decoding retains the joint fault information~\cite{muller2025improved} and enables correcting X and Z errors at once. The XYZ benchmark is constructed by encoding one half of 12 Bell states with 24 logical observables to protect. Joint \ac{fFTFM} reaches the accuracy of Relay-BP-XYZ-5 across all noise levels. At $p=0.003$, fFTFM-XYZ-3 reaches an \ac{LER} about $(5.41\pm1.2)\times10^{-6}$, comparable to Relay-BP-XYZ-5 at $(7\pm1)\times10^{-6}$. The two \ac{FTFM} curves remain slightly better than the reference at $p=0.004$ and $0.005$. 
Even a single converged \ac{FTFM} candidate therefore comes close to the reference that seeks five candidates through as many as 601 relay legs~\cite{muller2025improved}.
We also ran \ac{GARI}~\cite {maan2026decoding}, which applies cycle removal through graph augmentation and decodes using a layered min-sum algorithm. Single-core \ac{GARI}, using the best reported configuration, matches BP+OSD+CS-10, but is generally one order of magnitude worse than fFTFM and Relay-BP. With a 24-core ensemble, fFTFM is still roughly $2\times$ better in the low noise regime. It also sits roughly 30--40 times below BP+OSD+CS-10 and several hundred times below \ac{BP}.

\paragraph{Two-Gross Code Memory.}
Separate XZ decoding of the $[[288,12,18]]$ Two-Gross code uses $R=600$ attempts of 1536 cycles each and stops at the first valid correction. From previous experiments, we observe that higher marginal learning rates accelerate convergence but increase the risk of converging to a wrong logical coset.
Yet, on the Two-Gross code, stochastic decoding rarely yields wrong convergences compared to the Gross code. We thus assign the fastest learning rates. We estimate the \ac{NDS} at which decoding begins to stabilize, then test several multiples of this estimate using fewer cycles. We report these scales in \Cref{tab:decoder-parameters}, though they are not necessarily optimal. Unlike classical AWGN channels, the same closed-form \ac{NDS} prescription does not apply to circuit-level \acp{DEM} because their fault probabilities are heterogeneous. Deriving such a formula is left for future work. As shown in the bottom panel of \Cref{fig:circuit_level}, fFTFM-1 reaches $(2.41\pm 0.77)\times 10^{-8}$ at $p=0.0025$, decisively outperforming Relay-BP-5 and BP at all displayed noise levels despite collecting only one solution.

For XYZ decoding, the joint Two-Gross detector graph is significantly larger, containing 5,472 detectors and 213,408 error patterns. We also double GARI's iteration budget to 800 for each of its 24 parallel instances. The ensemble yields approximately one order of magnitude higher LER than fFTFM-XYZ-1 at \(p=0.005\), with the gap widening to factors of 110 and 215 at \(p=0.004\) and \(p=0.0035\), respectively. Meanwhile, fFTFM-XYZ-1 matches or surpasses Relay-BP-XYZ-5 at every reported noise level, showing that stochastic decoding retains its competitiveness on substantially larger detector graphs. To the best of our knowledge, this is the first demonstration of stochastic decoders at this scale.

The Two-Gross results are striking because fFTFM achieves superior decoding performance through stochastic message passing alone. Unlike Relay-BP, which serializes successive decoding legs to salvage failed attempts, and GARI, which trades spatial parallelism for layered inference, FTFM preserves full node-level parallelism while allowing arbitrarily many independent decoding attempts to execute concurrently, with only one-bit communication along the Tanner graph edges. Stochastic decoding thus belongs to a novel decoding class.

\begin{figure}
    \centering
    \begin{tikzpicture}
\begin{axis}[
    title={Gross code [[144,12,12]]},
    width=.88\linewidth,
    xmode=log,
    ylabel near ticks,
    xlabel={Stochastic decoding cycles per solution},
    ylabel={Shots (\%)},
    xmin=45,
    xmax=2850,
    ymin=0,
    ymax=6,
    legend pos=north east,
    legend style={font=\scriptsize, inner sep=1pt, row sep=-2pt},
    legend cell align=left,
]
\addplot[col1, const plot, no marks, line width=.75pt]
    table[x=cycles,y=percent] {figures/distribution-p0015.dat};
\addlegendentry{$p=0.0015$, mean 113.42}

\addplot[col2, densely dashed, const plot, no marks, line width=.75pt]
    table[x=cycles,y=percent] {figures/distribution-p002.dat};
\addlegendentry{$p=0.002$, mean 178.47}

\addplot[col5, densely dashdotted, const plot, no marks, line width=.75pt]
    table[x=cycles,y=percent] {figures/distribution-p002-burst.dat};
\addlegendentry{$p=0.002$, burst, mean 144.76}

\addplot[col3, densely dotted, const plot, no marks, line width=.75pt]
    table[x=cycles,y=percent] {figures/distribution-p003.dat};
\addlegendentry{$p=0.003$, burst, mean 282.18}

\addplot[black, loosely dashed, const plot, no marks, line width=.75pt]
    table[x=cycles,y=percent] {figures/distribution-p0015-tree.dat};
\addlegendentry{$p=0.0015$, TFM, mean 795.05}

\draw[col1, line width=.75pt]
    (axis cs:113.42189728000002,0) -- (axis cs:113.42189728000002,6);
\draw[col2, densely dashed, line width=.75pt]
    (axis cs:178.47546835897435,0) -- (axis cs:178.47546835897435,6);
\draw[col5, densely dashdotted, line width=.75pt]
    (axis cs:144.76,0) -- (axis cs:144.76,6);
\draw[col3, densely dotted, line width=.75pt]
    (axis cs:282.178879,0) -- (axis cs:282.178879,6);
\draw[black, loosely dashed, line width=.75pt]
    (axis cs:795.0460989913207,0) -- (axis cs:795.0460989913207,6);
\end{axis}
\end{tikzpicture}
\caption{Distributions of the number of stochastic decoding cycles on the [[144,12,12]] Gross code at physical error probabilities $p=0.0015$, $0.002$, and $0.003$. The horizontal axis reports stochastic cycles per shot to convergence per solution.}
    \label{fig:distribution}
\end{figure}
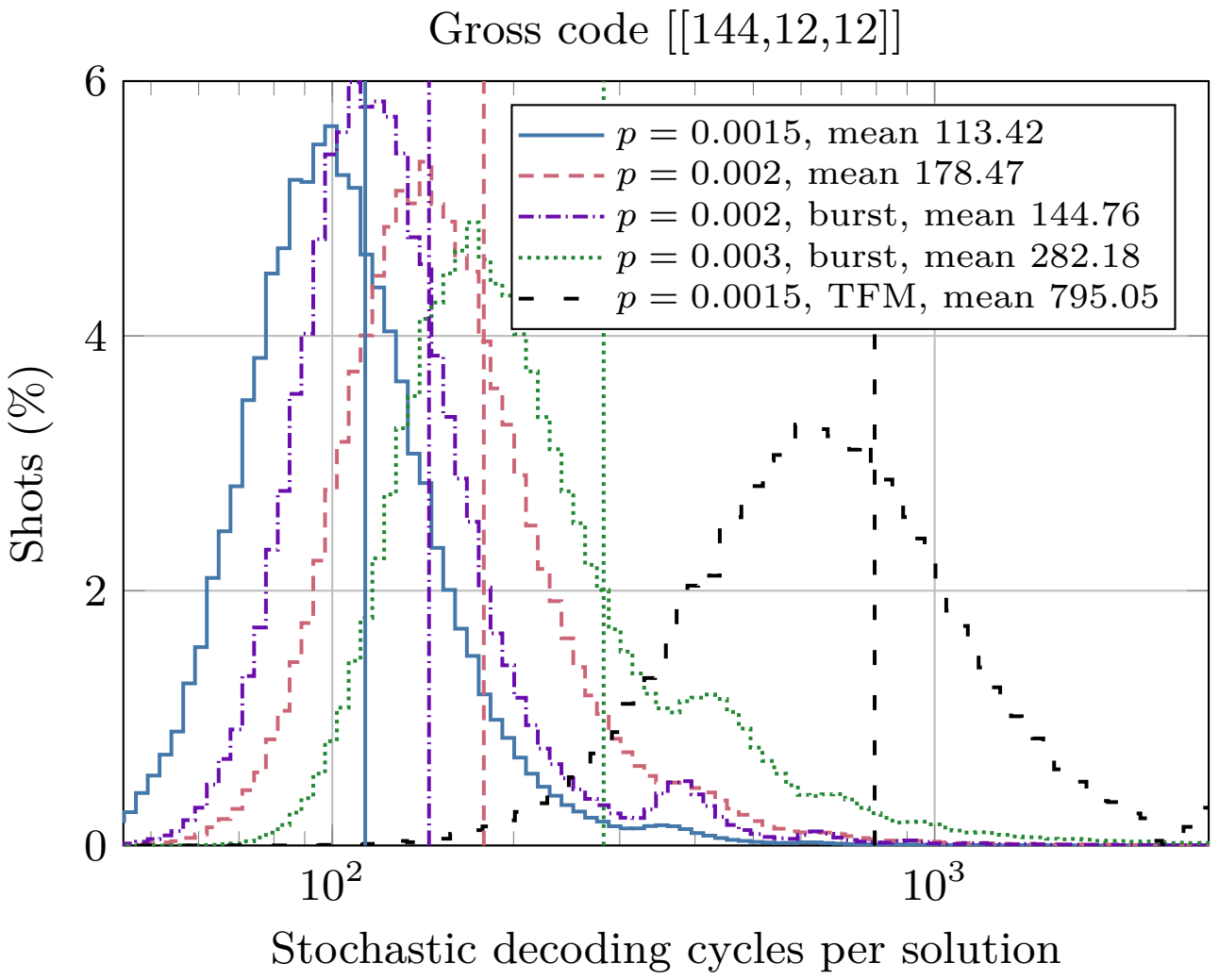

\subsection{Real-Time Decoding}
\label{sec:ftfm_realtime}
A real-time decoder must process syndromes at least as fast as they are produced to prevent a backlog~\cite{terhal2015quantum}.
For the Gross code, a decoding window spans 12 rounds of syndrome extraction, and a \ac{QEC} cycle time of \(1\,\mu\mathrm{s}\)~\cite{battistel2023real} would allow a budget of \(12\,\mu\mathrm{s}\) per window.
Following the analysis of Relay-BP, which assumes \(20\,\mathrm{ns}\) per \ac{BP} iteration based on a fully parallel \ac{FPGA} implementation~\cite{valls2021syndrome,muller2025improved}, this budget corresponds to about 600 iterations per window.
Sustained real-time operation is therefore possible as long as the mean number of decoding cycles per window stays below this budget~\cite{muller2025improved,maurer2025real}.

Stochastic hardware provides a substantial opportunity to reduce the cost of expensive \ac{BP} updates. A previous stochastic implementation uses four times fewer message interconnects and $36.1\,\%$ fewer lookup tables than its min-sum reference~\cite{tera2023flexible}. Earlier \ac{TFM} hardware also demonstrated a $56\,\%$ area reduction relative to a \ac{BP} implementation~\cite{tehrani2010majority}. Fast stochastic operation has also been demonstrated across a wide range of block lengths: a fully parallel $32\,768$-bit decoder achieves a $500\,\mathrm{MHz}$ clock after place-and-route in $90\,\mathrm{nm}$ CMOS~\cite{naderi2011delayed}, while a recent $3808$-bit design reports $750\,\mathrm{MHz}$ and $8.14\,\mathrm{Gb/s}$ in $3.84\,\mathrm{mm}^2$ of $90\,\mathrm{nm}$ CMOS~\cite{zheng2026high}. Additionally, a $55\,\mathrm{nm}$ stochastic decoder reports $57.6\,\mathrm{Gb/s}$ at $4.86\,\mathrm{pJ/bit}$~\cite{zhou2025shared}; another fabricated stochastic chip reported over $90\,\%$ fewer routing wires and an $11.5\,\%$ increase in energy efficiency~\cite{lee2015stochastic}. These results establish implementation precedents for compact, fast stochastic processing.

\begin{table}[t]
\centering
\caption{Decoding iterations at $p=0.001$.}
\label{tab:decoding-iterations}
\renewcommand{\arraystretch}{1.2}
\begin{tabular}{ccccc}
\hline
Number of solutions & Mean & Median & P99 & P99.9 \\
\hline
1 & 20.31 & 16 & 81  & 151 \\
2 & 29.85 & 22 & 120 & 226 \\
3 & 41.67 & 32 & 158 & 303 \\
\hline
\end{tabular}
\end{table}

In classical communication, \ac{NDS} lookup tables or conversion units must be implemented for stochastic LDPC decoders to rescale received channel priors \cite{tehrani2006stochastic, tehrani2008fully, tehrani2010majority, tera2023flexible, zheng2026high}. In contrast, syndrome-based \ac{qLDPC} decoding uses fault probabilities deduced by the \ac{DEM}. Thus, their post-\ac{NDS} priors can be precomputed and held fixed throughout decoding, eliminating the need for runtime conversion entirely.

The only meaningful change in complexity from prior stochastic architectures lies in \eqref{eq:factorrule}, which draws from fused odds. The equation can be rearranged as

$$\begin{gathered}
f_t=\mathbf{1}\!\left[\theta_{t-1}>T_{p_j}(U_t)\right],\\
T_{p_j}(u)=\frac{(1-p_j)u}{p_j(1-u)+(1-p_j)u}.
\end{gathered}$$

Again, because $p_j$ is known beforehand, the threshold $T_{p_j}$ can be implemented as a small lookup table. Importantly, the Gross code XZ graphs only contain 7--9 distinct priors, 10 in total, and the XYZ graph has 12. For example, with 4 bit threshold lookup and 12 bit \ac{TFM}, we report a \ac{LER} of $5.13\times 10^{-6}$ out of 1.5 million shots decoding the Gross code full XYZ graph at $p=0.003$, and $3.83\times 10^{-8}$ for XZ decoding at $p=0.001$ out of 200 million shots, from their respective $5.41\times 10^{-6}$ and $3.91\times 10^{-8}$ 16-bit references. Both also sit slightly below Relay-BP's reported \ac{LER}.

\Cref{fig:distribution} shows the distribution of the cycle counts for the Gross code under XYZ decoding. It reports mean per-solution workloads of $113.4$, $178.5$, and $282.2$ stochastic decoding cycles at $p=0.0015$, $0.002$, and $0.003$, respectively. 
With the zero-exit burst enabled at $p=0.002$, decoding is sped up by approximately $23\,\%$.
Using $S$ times the reported per-solution mean as a design workload limit gives budgets of $105.8$, $67.2$, and $42.5\,\mathrm{ns}$ per iteration for one candidate, or $35.3$, $22.4$, and $14.2\,\mathrm{ns}$ per iteration for three serial candidates. Even the last target requires only a $1.41$-fold reduction from the original $20\,\mathrm{ns}$ \ac{BP} reference period. Importantly, none of these attempts need to be run serially like Relay-BP; running 3 parallel cores only raises the mean cycle count to roughly $300$ at $p=0.003$. We also attempted separately tuned Tree TFM and MTFM\cite{tehrani2010majority} with tripled fFTFM's per-attempt budget. Even at the lowest noise level, they report a mean of 795.05 and 707.9 iterations respectively, roughly $7\times$ fFTFM's consumption, with severely degraded performance as noise increases.

At \(p=0.001\) under XZ decoding, collecting three solutions serially requires only \(110.58\) iterations on average, with a median of \(84\) and a per-solution mean of $36$. As shown in Table~\ref{tab:decoding-iterations}, enabling 3 parallel cores yields means of $20.31$, $29.85$, and $41.67$ for finding $1/2/3$ solutions, respectively. Adopting the deliberately underestimated BP budget for our stochastic decoders, we report that within $600$ iterations, $99.995\,\%$ of shots found a solution, $99.988\,\%$ found 2 and $99.979\,\%$ found all 3. In this work, we focus on protecting quantum memory, where avoiding the backlog problem requires a low average-case decoding time\cite{muller2025improved}. The above analysis thus suggests a credible path towards real-time decoding.

Meanwhile, Relay-BP consumes around $20$ iterations to find its first solution, and requires 5 to match fFTFM-3, with real-time operation projected in the low-noise regime using average iterations\cite{maurer2025real}. GARI's accuracy, in contrast, depends on a 24-core randomized ensemble, projected to require eight FPGAs~\cite{bascones2026scalable,maan2026decoding}. Its reported FPGA timing of $6.302\,\mu$s per iteration permits fewer than $1.90$ iterations on average within a $12\,\mu$s decoding window. 
However, it evaluates only Z-basis memory, differing from Relay-BP's benchmarks\cite{maan2026decoding}. The authors report a doubled iteration count when requiring both bases to converge, making it very challenging to meet real-time.

\section{Conclusion}
We presented \ac{FTFM}, a stochastic decoder with one-bit messages for quantum \ac{LDPC} codes.
We showed that a tree-based \ac{TFM} variable node, in its best arrangement, is equivalent to a flat rule that compares the current majority with the previous output.
This rule replaces the replicated recursive trees with one shared count and simple per-output logic.
Because the flat rule counts the incoming check messages directly, factorized learning trains the forecast memory on these messages alone and keeps it learning during conflicts.

On the classical WiMAX code, flattening reduces the frame error rate substantially at low \ac{TFM} precision and lowers the mean number of decoding cycles in every comparison.
On the Gross code under code-capacity decoding, factorized learning gives the lowest \ac{LER} among the stochastic decoders at reduced decoding iterations. On fault-tolerant memory under circuit-level noise using rotated surface, Gross, and Two-Gross codes, \ac{fFTFM} has similar \ac{LER} performance to Relay-BP. 

Classical stochastic decoders have demonstrated substantial gains in throughput, area, and energy efficiency through one-bit communication and simple local computation, with \ac{BP} as the main reference for decoding accuracy. Our results reverse the long-standing assumption that stochastic decoders are merely economical \ac{BP} alternatives, showing orders-of-magnitude better performance. 
Modern \ac{qLDPC} decoding remains largely centered on \ac{BP}, with recent advances augmenting it through memory, ensembles, search, and post-processing.
\Ac{FTFM}, in contrast, emerges directly from classical stochastic decoding, requiring no quantum-specific modifications to its inference mechanism.

Its ability to achieve ultra-low logical error rates comparable to specialized quantum decoders demonstrates that such reliability can arise from general-purpose stochastic inference rather than quantum-specific engineering. This work thus paves a new path toward practical quantum error correction.

\FloatBarrier
\bibliography{references}

\end{document}